\documentclass[11pt]{article}
\usepackage{graphicx} 
\usepackage[margin=1in]{geometry} 
\usepackage[utf8]{inputenc} 
\usepackage[T1]{fontenc} 
\usepackage{ae} 
\usepackage{amsmath} 
\usepackage{amssymb} 
\usepackage{amsfonts} 
\usepackage{mathrsfs}
\usepackage{amsthm} 
\usepackage{bbm} 
\usepackage{units} 
\usepackage[version=4]{mhchem} 
\usepackage{icomma} 
\usepackage{color} 
\usepackage{graphicx} 
\usepackage{wrapfig} 
\usepackage{subfig} 
\usepackage{textcomp} 
\usepackage{hyperref} 
\usepackage{verbatim} 
\usepackage{enumerate}
\usepackage{multirow} 
\usepackage[titletoc]{appendix} 
\usepackage[nottoc]{tocbibind}
\usepackage{gensymb} 
\usepackage{float} 
\usepackage{cite}
    
\usepackage{svg}
\usepackage{mathtools}
\usepackage{tensor}

\usepackage{adjustbox}
\usepackage{cancel}
\usepackage{tikz}

\usepackage{longtable}

\newcommand\numberthis{\addtocounter{equation}{1}\tag{\theequation}}
\hypersetup{colorlinks, citecolor=black,
filecolor=black, linkcolor=black,
urlcolor=black}

\DeclareMathOperator{\arcsinh}{arcsinh}

\DeclareMathOperator{\R}{\mathbb{R}}
\DeclareMathOperator{\N}{\mathbb{N}}

\DeclareMathOperator{\indicator}{\mathbf{1}}

\DeclareMathOperator{\supp}{supp}

\numberwithin{equation}{section}  
\numberwithin{figure}{section}	  
\numberwithin{table}{section}	

\newtheoremstyle{theoremstyle}
  {0.5em}{0.5em}
  {\itshape}
  {}
  {\bfseries}
  {}
  {0.7em}
  {}
\newtheoremstyle{definitionstyle}
  {0.5em}{0.5em}
  {}
  {}
  {\bfseries}
  {}
  {0.7em}
  {}
  \newtheoremstyle{notestyle}
  {0.5em}{0.5em}
  {}
  {}
  {\bfseries}
  {:}
  {0.7em}
  {}

\theoremstyle{theoremstyle}
\newtheorem{theorem}{Theorem}[section]
\newtheorem{lemma}[theorem]{Lemma}
\newtheorem{corollary}[theorem]{Corollary}
\newtheorem{proposition}[theorem]{Proposition}
\theoremstyle{definitionstyle}
\newtheorem{definition}[theorem]{Definition}

\newtheorem{remark}[theorem]{Remark}

\theoremstyle{notestyle}

\makeatletter
\renewenvironment{proof}[1][Proof]{%
  \par\pushQED{\qed}%
  \normalfont%
  \topsep6\p@\@plus6\p@\relax
  \trivlist
  \item[\hskip\labelsep{\bfseries #1:}]%
}{%
  \popQED\endtrivlist\@endpefalse
}
\makeatother

\title{Static solutions to the Einstein--Vlasov system as minimisers to the particle number-Casimir functional}
\author{Håkan Andréasson \\
        Department of Mathematical Sciences\\
        Chalmers University of Technology\\
        University of Gothenburg\\
        SE-41296 Göteborg, Sweden\\
        email: hand@chalmers.se\\[0.5cm]
        Edvin Martinson \\
        Department of Mathematical Sciences\\
        Chalmers University of Technology\\
        University of Gothenburg\\
        SE-41296 Göteborg, Sweden\\
        email: edvmar@chalmers.se}
\date{\today}

\begin{document}

\maketitle

\begin{abstract}
We prove that minimisers to the particle number-Casimir functional obtained in \cite[Theorem 2.2]{AndreassonKunze2025_ExistanceOfMinimizer} are isotropic static solutions to the spherically symmetric Einstein--Vlasov system provided that the compactness parameter, $\beta \in (0, 1/2)$, which bounds $m / r \leq \beta$, is small enough. 
We give an explicit smallness condition on $\beta$ based on a central redshift parameter. Furthermore, we show that the CBEC condition introduced in \cite{AndreassonKunze2025_ExistanceOfMinimizer} is fulfilled for $k \in (0, 3/2)$, which corrects \cite[Lemma 4.2]{AndreassonKunze2025_ExistanceOfMinimizer} and by extension proves \cite[Theorem 2.2]{AndreassonKunze2025_ExistanceOfMinimizer} for $k \in (0, 3/2)$.
\end{abstract}

\section{Introduction}
\label{sec:Introduction}

The Einstein--Vlasov system is a system of PDEs that arises when the Vlasov equation of kinetic theory is coupled to the Einstein equations of General Relativity. It describes the time evolution of a self-gravitating collisionless ensemble of particles, whose distribution is described by a density function $f=f(t, x, v)\geq 0$ on phase-space. 
Depending on the application, these `particles' can represent stars, galaxies or even clusters of galaxies.
For a general review, we refer to \cite{Andreasson2011_LivingReview}.

In the spherically symmetric case, there exists a wide range of static solutions, see e.g. \cite{Andreasson2011_LivingReview,Andreasson2021_MasslessStatesBH, Andreasson2007_OnStaticShells, AndreassonFajmanThaller2017_PhotonShellsGeons,RammingRein2013_KineticFluid,ReinRendall1993_StaticSolutionsEV}. From general physics principles, one would expect that such solutions can be obtained as minimisers of a variational problem. In \cite{Wolansky2001}, Wolansky claimed that a subclass of static solutions are minimisers to a particle number-Casimir functional. However, the proof contained severe gaps \cite{AndreassonKunze2020_CommentsOnWolansky}, and the question whether a subclass of static solutions can be obtained as minimisers of a variational problem has remained open.

The main motivation for this question is due to its relation to stability. In the Newtonian analogue, the Vlasov--Poisson system, Guo and Rein first obtained non-linear stability of static solutions by showing that such solutions minimise an energy-Casimir functional \cite{GuoRein1999_VPstability}. Since then, many quite general stability results for the Vlasov--Poisson system have been obtained, see e.g. \cite{Rein2007_CollisionlessKineticEquations, LemouMehatsRaphael2012_VPstability}. For the Einstein--Vlasov system, \textit{linear} stability and instability have been established in the Newtonian and high-redshift limits \cite{HadzicRein2013_EVstability,HadzicRein2015_EVstability_limit, HadzicLinRein2021_EVinstability} (or \cite{Rein2023_stabilityreview} for a topical review), but \textit{non-linear} stability, or even non-linear instability, remains open.

As explained in \cite{AndreassonKunze2025_ExistanceOfMinimizer}, the problem of obtaining static solutions as minimisers naturally splits into two parts: (A) formulate a variational problem and prove the existence of a minimiser; (B) show that this minimiser is a static solution to the Einstein--Vlasov system for some choice of parameters. A major difficulty arises from the non-compactness of minimising sequences in the Einstein--Vlasov case. In \cite{AndreassonKunze2025_ExistanceOfMinimizer}, the authors overcome this and prove the existence of a minimiser using a novel mass-rearrangement technique. In addition, they provide partial results for (B), but are not able to finalise the argument. 

The aim of the present paper is to correct an error in the proof of (A) in \cite{AndreassonKunze2025_ExistanceOfMinimizer} and to finalise the argument of (B). In other words, the aim is to obtain static solutions of the Einstein--Vlasov system as minimisers to the particle number-Casimir functional. In the Vlasov--Poisson case, the analogous result immediately yields non-linear stability, but as remarked in \cite{AndreassonKunze2025_ExistanceOfMinimizer}, this is not the case in the relativistic setting due to the obstacle formulation required. Nevertheless, we hope that this result will motivate further research on the topic.

We now present some more details on the problem considered and state our main results. The general setup is that of \cite{AndreassonKunze2025_ExistanceOfMinimizer}, and we repeat the relevant parts here.
We define the particle number-Casimir functional as
\begin{equation}\label{eqn:intro_Dfunc}
    \mathcal{D}(f) := \int_{\R^3}\int_{\R^3} e^{\lambda}( \chi(f) - f )\, dxdv\,,
\end{equation}
with $\chi(f) = \frac{k}{k+1}f^{1+1/k}$ and $k>0$. Here, $\lambda=\lambda(r)$ is a metric function that depends on $f=f(x, v)$ through the Einstein equations by 
\begin{equation}\label{eqn:explambda_def}
    e^{\lambda(r)} = \left(1-\frac{2m(r)}{r}\right)^{-1/2}\,,
\end{equation}
where, as usual, the energy density is
\begin{equation}\label{eqn:rho_x}
    \rho(x) = \int_{\R^3} \sqrt{1+|v|^2} f(x, v)\,dv\,,
\end{equation}
and the mass function is defined by
\begin{equation}\label{eqn:mass_def}
    m(r) = 4\pi \int_0^{r} s^2 \rho(s) \,ds\,.
\end{equation}
For fixed $M>0$ and $\sigma_0 > 0$, we minimise $\mathcal{D}$ over the set
\begin{equation}
\begin{aligned}
\mathcal{A} = \mathcal{A}_{M,\sigma_{0}}:= &\{ f = f(x, v)\geq 0 \text{ is measurable and spherically symmetric, }\\
 &\int_{\R^3}\int_{\R^3}\,\sqrt{1+|v|^2}\,f(x, v) \, dxdv=M,
 \rho(r)\leq \sigma_{0}\text{ for a.e. } r\in[0,\infty)\,\}\,.
\end{aligned}
\label{eqn:intro_setAdef}
\end{equation}
In addition, we require that
\begin{equation}\label{eqn:sigma0_bound}
   0 < \sigma_{0} \leq \min \left\{ 1, \frac{3\beta^3}{4\pi M^{2}}\right\}\,,
\end{equation}
for some fixed $\beta\in(0, 1/2)$. A consequence of the obstacle condition $\rho\leq \sigma_0$ in \eqref{eqn:intro_setAdef} is then that for $f\in\mathcal{A}$, we have $2m/r \leq 2\beta < 1$, cf.  \cite[Remark 4.1]{AndreassonKunze2025_ExistanceOfMinimizer}. In particular,
\begin{equation} \label{eqn:explambda_bounds}
    1\leq e^{\lambda} \leq c_{\beta} := (1-2\beta)^{-1/2} \,.
\end{equation}

By \cite[Theorem 2.2]{AndreassonKunze2025_ExistanceOfMinimizer}, there is a minimiser $f_0\in\mathcal{A}$ such that $\mathcal{D}(f_0) = \inf_{f\in\mathcal{A}} \mathcal{D}(f)$ for $k\in(0, 2]$. A key assumption in the proof is the \textit{Casimir-binding-energy condition} (CBEC) \cite[Definition 1.1]{AndreassonKunze2025_ExistanceOfMinimizer}, which we restate here.
\begin{definition}\label{def:CBEC}
    The Casimir-binding-energy condition (CBEC) is fulfilled if
    \begin{equation*}
        I := \inf_{f\in\mathcal{A}}\mathcal{D}(f) < - M \,.
    \end{equation*}
\end{definition}
This is used to control the radial support of the minimising sequence and to conclude the existence of a minimiser. In \cite[Lemma 4.2]{AndreassonKunze2025_ExistanceOfMinimizer} it is claimed that CBEC is fulfilled for all $k>0$, which justifies the assumption. However, the proof contains an error. Specifically, the expression of $\theta(b)$ in the proof of \cite[Lemma 4.2]{AndreassonKunze2025_ExistanceOfMinimizer} should have an $\arcsinh b$ instead of $\arcsin b$. In the subsequent expansions the leading order terms then cancel and a restriction on $k$ is needed for the higher order terms. Our first result is to correct this and can be stated as follows. 
\begin{proposition}\label{prop:cbec}
    Let $k\in(0, 3/2)$, then there exists a function $h\in\mathcal{A}$ such that $\mathcal{D}(h) < 0$ and $|\mathcal{D}(h)|>M$. In particular, CBEC is fulfilled.
\end{proposition}
The proof is presented in Section \ref{sec:ProofCbec} and is relatively straightforward. It follows the same setup as in \cite[Lemma 4.2]{AndreassonKunze2025_ExistanceOfMinimizer}. Specifically, we consider $h(x, v) =  A \indicator_{\{ |x| \leq R \}} \indicator_{\{ |v| \leq V \}}\,,$ and choose $A, R, V > 0$ such that the stated properties hold. This is possible for $A$ small enough if $k\in(0, 3/2)$.

Proposition \ref{prop:cbec} justifies the assumption of CBEC and proves \cite[Theorem 2.2]{AndreassonKunze2025_ExistanceOfMinimizer} for $k\in(0, 3/2)$. Note that the previous restriction $k\leq 2$ stems from a convexity condition which is unrelated to CBEC. Furthermore, we note that the range $k\in(0, 3/2)$ coincides with the analogous Vlasov--Poisson case, cf. \cite[Theorem 2.1 - Version 1]{Rein2007_CollisionlessKineticEquations}, as well as numerical results for isotropic static solutions.

The main purpose of this paper is to finalise the arguments in \cite[Section 7]{AndreassonKunze2025_ExistanceOfMinimizer} to prove that minimisers are indeed static solutions. By construction, the critical points of $\mathcal{D}$ are the sought-after static solutions, i.e. the first variation of $\mathcal{D}$ is zero exactly for the static solutions considered, cf. \cite{Wolansky2001}. However, the obstacle in the set $\mathcal{A}$ introduces additional `boundaries', and the minimiser need not correspond to a critical point. To show that a minimiser is a static solution, a key part is thus to show that it stays away from the obstacle.

We let $f_{0}$ be a minimiser obtained in \cite[Theorem 2.2]{AndreassonKunze2025_ExistanceOfMinimizer} for $k \in (0, 3/2)$. From the Einstein equations, we define $\mu_{0}$ and $\lambda_{0}$ by
\begin{equation} \label{eqn:mu0_lambda0_def}
    \mu_{0} := -\int_{r}^{\infty} e^{2\lambda_{0}} \left( 4\pi sp_{0} + \frac{m_{0}}{s^{2}} \right) \,ds \,, \;\;\; e^{\lambda_{0}}:= \left( 1- \frac{2m_{0}}{r} \right)^{-1/2}
\end{equation}
so that
\begin{equation} \label{eqn:mu0_lambda0_prime}
    \begin{rcases}
    \mu_{0}' = e^{2\lambda_{0}}\left( 4\pi r p_{0} + \frac{m_{0}}{r^{2}} \right)\\
    \lambda_{0}' = e^{2\lambda_{0}}\left( 4\pi r \rho_{0} - \frac{m_{0}}{r^{2}} \right)
    \end{rcases} \implies \mu_{0}'+\lambda_{0}' = e^{2\lambda_{0}}4\pi r(\rho_{0}+p_{0})\,.
\end{equation}
For notational purposes, we introduce $\mathcal{E}:=\sqrt{ 1+|v|^{2} } = \sqrt{ 1+w^2 + L/r^2 }$. In standard spherically symmetric coordinates $(r, w, L)$, which describe the radius, radial momentum and squared angular momentum, see e.g. \cite{Rein1995_Habilitation} for details, the energy density and radial pressure are
\begin{align} \label{eqn:rhop_def}
    \rho_{0}(r) &= \frac{\pi}{r^{2}} \int_{\mathbb{R}}\int_{\mathbb{R}_{+}} \mathcal{E}f_{0}(r, w, L)\,dLdw \,,\\
    p_{0}(r) &= \frac{\pi}{r^{2}} \int_{\mathbb{R}}\int_{\mathbb{R}_{+}} \frac{w^{2}}{\mathcal{E}}f_{0}(r, w, L)\,dLdw \,,
\end{align}
and the mass function is $m_0 = m_{f_0}(r)$ as in \eqref{eqn:mass_def}.

In addition, \cite[Theorem 2.2]{AndreassonKunze2025_ExistanceOfMinimizer} guarantees compact support of $f_0$ and we may define
\begin{equation}\label{eqn:main_R_0_def}
    R_{0} := \inf\{ R > 0 : f_{0}(r, w, L)=0 \text{ for a.e. } r \in [R, \infty), w \in \mathbb{R} , L \in \mathbb{R}_{+} \}\,.
\end{equation}

Finally, before stating our main theorem, we need to introduce the continuous map $\varrho:(0, 1] \to \mathbb{R}$ defined by
\begin{equation} \label{eqn:varrho_map}
    \varrho(\varepsilon) := \int_{\mathbb{R}^3} \mathcal{E} (1 - \varepsilon \mathcal{E} )_{+}^k \, dv \,.
\end{equation}
Since $\mathcal{E}\geq 1$, we have $\varrho(1)=0$. Moreover, if $\varepsilon' < \varepsilon$, then $\varrho(\varepsilon')>\varrho(\varepsilon)$, since both the integrand and its support increase. Thus, $\varrho$ is strictly decreasing and, in particular, injective. In fact, $\varrho(\varepsilon)\to\infty$ as $\varepsilon\to0$, so $\varrho$ is a bijection onto $[0, \infty)$ and we can define
\begin{equation} \label{eqn:eps_sigma0_def}
    \varepsilon_{\sigma_{0}} := \varrho^{-1}(\sigma_{0}) \in (0, 1)\,.
\end{equation}
We remark that in the notation of \cite{AndreassonKunze2023_SIAM} (with $\alpha=1$), $\varrho(\varepsilon)=-\frac{4\pi}{k+1}G'(\varepsilon)$, and so $\varepsilon_{\sigma_{0}}=(G')^{-1}\left( - \frac{k+1}{4\pi} \sigma_{0} \right)$. Properties of $G'$ are given in \cite[Appendix A, Lemma 1.4]{AndreassonKunze2023_SIAM}.

With this, we are able to state our main theorem. 

\begin{theorem} \label{thm:main_static}
    Let $k\in(0, 3/2)$. Suppose $\beta$ is small enough to fulfil
    \begin{equation} \label{eqn:beta_redshiftbound}
        \frac{2\beta}{1-2\beta} < \ln \frac{1}{\varepsilon_{\sigma_{0}}}\,,    
    \end{equation}
    then a minimiser, $f_{0}$, from \cite[Theorem 2.2]{AndreassonKunze2025_ExistanceOfMinimizer} is the static solution
    \begin{equation}\label{eqn:f0_static_theorem}
        f_{0}(r, w, L) = (1-e^{\mu_{0}(r)-\mu_{0}(R_{0})}\mathcal{E})_{+}^{k}\,.        
    \end{equation}
    Moreover, $\rho_0(r) < \sigma_0$ for all $r\geq 0$, so the minimiser stays strictly away from the obstacle in $\mathcal{A}$.
\end{theorem}
The proof is given in Section \ref{sec:ProofTheorem} and builds on the results of \cite[Section 7]{AndreassonKunze2025_ExistanceOfMinimizer}. As explained above, the general idea is to show that $0 < \rho_{0}(r) < \sigma_{0}$ on $[0, R_0)$, to conclude that the minimiser corresponds to a critical point of $\mathcal{D}$. 

Before presenting the proofs, we discuss the condition \eqref{eqn:beta_redshiftbound} in more detail. 
First of all, it is not immediately clear that \eqref{eqn:beta_redshiftbound} is non-vacuous, since both sides depend on the parameters and go to zero as $\beta \to 0$. We show in Section \ref{sec:Smallness} that for each $k\in(0, 3/2)$, there are $\beta$ and $M$ small enough to fulfil \eqref{eqn:beta_redshiftbound}. In particular, Proposition \ref{prop:smallness_M} gives a sufficient condition for \eqref{eqn:beta_redshiftbound} of the form
\begin{equation*}
    C \beta^{3/2} \leq M < C_{k}(1-2\beta)^{(3/2+k)/2}\beta^{(3/2-k)/2}\,,    
\end{equation*}
where $C$ and $C_{k}$ are constants. 

The condition in \eqref{eqn:beta_redshiftbound} also gives an upper bound on $M$, but as described in Section \ref{sec:systemscaling}, we can rescale the system to attain any $M>0$ by redefining \eqref{eqn:intro_Dfunc}, cf. \cite{AndreassonKunze2025_ExistanceOfMinimizer}. The condition should thus be interpreted as a smallness condition on the compactness parameter, $\beta\geq m/r$, which is in line with the CBEC stability conjecture of \cite{AndreassonKunze2025_ExistanceOfMinimizer}, the linear results \cite{HadzicRein2013_EVstability, HadzicRein2015_EVstability_limit, HadzicLinRein2021_EVinstability}, and numerical studies \cite{AndreassonRein2006_Numerical, GuntherReinStraub2021a_Numerical}, which all indicate that such a condition is needed for stability. It would be of great interest to investigate how \eqref{eqn:beta_redshiftbound} is related to CBEC and non-linear stability of static solutions.

Finally, the right-hand side of \eqref{eqn:beta_redshiftbound} is related to the central redshift of a static solution with central density $\sigma_0$ in the following way. Let $f$ be a static solution of form \eqref{eqn:f0_static_theorem} with boundary $r = R_f$ and central density $\rho_{f}(0) = \sigma_{0}$. Then $\varrho( e^{\mu_f(0) - \mu_f(R_f)}) = \rho_{f}(0) =\sigma_0$, so $\varepsilon_{\sigma_0}=e^{\mu_f(0) - \mu_f(R_f)}$. Following \cite{HadzicRein2013_EVstability,HadzicLinRein2021_EVinstability}, we define the central redshift as 
\begin{equation} \label{eqn:redshift}
    z_{c}(f) := e^{\mu_{f}(R_{f})-\mu_{f}(0)} - 1\,,
\end{equation}
which is the redshift of a photon emitted at the centre and received at the boundary $r = R_f$. Hence, $1/\varepsilon_{\sigma_0} = z_c(f) + 1$ and \eqref{eqn:beta_redshiftbound} is a bound on the compactness parameter, $\beta$, in terms of the central redshift of a static solution with central density $\sigma_0$.

The paper is organised as follows. In the next section, we provide the proof of Proposition \ref{prop:cbec}, which is essentially independent of the rest of the paper. 
The proof of Theorem \ref{thm:main_static} is then presented in Section \ref{sec:ProofTheorem} together with a brief outline which highlights the connections to the partial results in \cite[Section 7]{AndreassonKunze2025_ExistanceOfMinimizer}. 
In Section \ref{sec:Smallness}, the smallness condition in \eqref{eqn:beta_redshiftbound} is discussed further and we provide an explicit sufficient condition for \eqref{eqn:beta_redshiftbound} in terms of only $M$ and $\beta$. 
To put this discussion in the right light, we finally remark on the scaling properties of the system, which allow us to attain any $M>0$ and interpret \eqref{eqn:beta_redshiftbound} solely as a bound on the compactness parameter, $\beta$.

\subsection*{AI disclosure}
The main results of this paper, Proposition \ref{prop:cbec} and Theorem \ref{thm:main_static}, were achieved in collaboration with Claude Opus 5.5. The manuscript was written by the authors independently but has been reviewed by Claude. The authors take full responsibility for the correctness of all results presented in this paper.

\section{Proof of Proposition \ref{prop:cbec}}
\label{sec:ProofCbec}
\begin{proof}[Proof of Proposition \ref{prop:cbec}]
    Let $q \in \left( \frac{1}{3} , \frac{1}{k}- \frac{1}{3}\right)$ and note that this is possible for any $k\in(0, 3/2)$. Consider
    \begin{equation}\label{eqn:hdef}
        h(x, v) =  A \indicator_{\{ |x| \leq R \}} \indicator_{\{ |v| \leq V \}}\,,
    \end{equation}
    for some $A, R, V > 0$ to be defined. We note that $A$ is to be chosen small, so in particular we can assume that $A\leq 1$. Next, we define for notational purposes
    \begin{equation*}
        \varphi(V) := \int_{|v|\leq V} \sqrt{ 1+|v|^{2} }\,dv\,.
    \end{equation*}
    For $h \in \mathcal{A}$, we need
    \begin{equation*}
        M = \int_{\mathbb{R}^3}\int_{\mathbb{R}^3} \sqrt{ 1+|v|^{2} } h(x,v) \; dxdv = A \frac{4\pi}{3} R^3 \int_{|v|\leq V} \sqrt{ 1+|v|^{2} }\,dv = A \frac{4\pi}{3} R^3\varphi(V)\,,
    \end{equation*}
    so we choose
    \begin{equation}\label{eqn:Rdef}
        R := \left(\frac{3M}{4\pi A\varphi(V)} \right)^{1/3}\,.
    \end{equation}
    Moreover, we need to restrict the energy density
    \begin{align*}
        \rho(x) &= \int_{\mathbb{R}^3} \sqrt{ 1+|v|^{2} }\, h(x,v) \,dv = A\,\mathbf{1}_{\{ |x| \leq R \}} \varphi(V)  \\
        &\leq A\,\mathbf{1}_{\{ |x| \leq R \}} \int_{|v|\leq V} \sqrt{ 1+V^{2} }\,dv =  A\,\mathbf{1}_{\{ |x| \leq R \}} \sqrt{ 1+V^{2} } \frac{4\pi}{3} V^3\,.
    \end{align*}
    Let $V := A^{q}$, then for all $r\in[0,\infty)$
    \begin{equation*}
        \rho(r) \leq \frac{4\pi}{3} A^{1+3q} \sqrt{ 1+A^{2q} } \to 0 \text{ as } A \to 0.
    \end{equation*}
    Hence, for sufficiently small $A$, we have $\rho \leq \sigma_{0}$ and thus $h \in \mathcal{A}$. Specifically, using $A \leq 1$, we get 
    \begin{equation*}
        \rho(r) \leq \frac{4\pi}{3} A^{1+3q} \sqrt{ 2 } \leq \sigma_{0}    
    \end{equation*}
    if
    \begin{equation}\label{eqn:Adef1}
        A \leq \min\left\{ 1 \,,\, \left( \frac{3\sigma_{0}}{4\pi \sqrt{ 2 }} \right)^{\frac{1}{1+3q}} \right\}\,.
    \end{equation}
    We conclude that $h\in\mathcal{A}$ if $R$ is defined as in \eqref{eqn:Rdef}, $V=A^q$ and $A$ is small enough to fulfil \eqref{eqn:Adef1}.
    Next, we show that $h$ has the desired properties. By \eqref{eqn:Rdef},
    \begin{equation*}
        m(r) = 4\pi \int_{0}^{r} s^2 \rho(s) \,ds = \begin{cases}
        \frac{4\pi r^3}{3} A \varphi(V) = M \frac{r^3}{R^3}\;,& r \leq R \\
        M\;, &r > R
        \end{cases}\,,
    \end{equation*}
    and, hence, on the support $r\leq R$ we get
    \begin{equation}\label{eqn:explambda}
        e^{\lambda(r)} = \frac{1}{\sqrt{ 1-\frac{2m}{r} }} = \frac{1}{\sqrt{ 1-2M \frac{r^2}{R^3} }} =  \frac{1}{\sqrt{ 1- z \frac{r^2}{R^2} }}\,,
    \end{equation}
    where we define the compactness ratio $z := \frac{2M}{R}$. Note that $z\leq 2\beta < 1$ since $\rho\leq \sigma_0$ by \cite[Remark 4.1]{AndreassonKunze2025_ExistanceOfMinimizer}. 
    Since $h=A\leq 1$ on its support and $\chi(A)-A = -A\left( 1-\frac{k}{k+1}A^{1/k} \right) <0$, we can use \eqref{eqn:explambda} and \eqref{eqn:Rdef} to write
    \begin{align*}
        \mathcal{D}(h) &= \int_{\mathbb{R}^3}\int_{\mathbb{R}^3} e^\lambda (\chi(h)-h) \,dxdv \\
        &= -A\left( 1-\frac{k}{k+1}A^{1/k} \right) \left(\int_{|v|\leq V} dv\right) 4\pi \int_{0}^{R} r^2 \frac{1}{\sqrt{ 1-z \frac{r^2}{R^2}}}\,dr \\
        &= -A\left( 1-\frac{k}{k+1}A^{1/k} \right) \frac{4\pi}{3} V^3  4\pi R^3  \int_{0}^{R} \frac{r^2}{R^2}\frac{1}{\sqrt{1-z \frac{r^2}{R^2}}} d\left(\frac{r}{R}\right) \\
        &=-A\left( 1-\frac{k}{k+1}A^{1/k} \right) \frac{16\pi^{2}}{3} V^3  R^3  \int_{0}
        ^1 s^2 \frac{1}{\sqrt{1-zs^2}} ds \\
        &= -A\left( 1-\frac{k}{k+1}A^{1/k} \right) \frac{16\pi^{2}}{3} V^3 \frac{3M}{4\pi A\varphi(V)} \psi(z) \\
        &=-\left( 1-\frac{k}{k+1}A^{1/k} \right)  \frac{4\pi V^3}{\varphi(V)} \psi(z) M \,, \numberthis\label{eqn:Dh_expansion}
    \end{align*}
    where we have defined 
    \begin{equation*}
        \psi(z) := \int_{0}^1 \frac{s^2}{\sqrt{  1-zs^2}}ds\,.
    \end{equation*}
    From \eqref{eqn:Dh_expansion}, it is clear that $\mathcal{D}(h)<0$, since all the factors are positive. Moreover, it follows that
    \begin{equation}\label{eqn:CBEC_rewritten}
        \frac{|\mathcal{D}(h)|}{M} = \left( 1-\frac{k}{k+1}A^{1/k} \right)  \frac{4\pi V^3}{\varphi(V)} \psi(z)\,,
    \end{equation}
    so $\frac{|\mathcal{D}(h)|}{M}> 1$ if the RHS of \eqref{eqn:CBEC_rewritten} is strictly greater than 1.
    Using that $\sqrt{ 1+u^2 }\leq 1+\frac{u^2}{2}$ we get 
    \begin{equation*}
        \varphi(V) = 4\pi \int_{0}^V u^2\sqrt{ 1+u^{2} }\,du \leq 4\pi \int_{0}^V u^2\left( 1+\frac{u^2}{2} \right) du = \frac{4\pi}{3}V^3 \left( 1 + \frac{3}{10}V^2 \right)\,, 
    \end{equation*}
    and, hence,
    \begin{equation}\label{eqn:2ndfactor}
        \frac{4\pi V^3}{\varphi(V)} \geq \frac{3}{1+\frac{3}{10}V^2} = \frac{3}{1+\frac{3}{10}A^{2q}}\,.
    \end{equation}
    Moreover, for $0\leq t<1$,  $(1-t)^{-\frac{1}{2}} \geq 1 + \frac{t}{2}$ so
    \begin{equation*}
        \psi(z) = \int_{0}^1 \frac{s^2}{\sqrt{  1-zs^2}}ds \geq \int_{0}^1 s^2\left( 1+\frac{zs^{2}}{2} \right)ds  = \frac{1}{3} + \frac{z}{10}\,.
    \end{equation*}
    Recall that $V=A^q$, so that 
    \begin{equation*}
        \varphi(V) = \int_{|v|\leq V} \sqrt{ 1+|v|^{2} }\,dv  \geq \int_{|v|\leq V}\,dv  = \frac{4\pi}{3} V^3 = \frac{4\pi}{3} A^{3q}\,,
    \end{equation*}
    which together with \eqref{eqn:Rdef} implies that
    \begin{equation*}
        z = \frac{2M}{R} = 2M \left(\frac{4\pi A\varphi(V)}{3M} \right)^{1/3}\geq 2\left(\frac{16\pi^2M^2}{9} \right)^{1/3} A^{1/3+q} =: 2C A^{1/3+q}\,,
    \end{equation*}
    and finally
    \begin{equation}\label{eqn:3rdfactor}
        \psi(z) \geq \frac{1}{3} + \frac{C}{5}  A^{1/3+q} \,.
    \end{equation}
    Combining \eqref{eqn:2ndfactor} and \eqref{eqn:3rdfactor} in \eqref{eqn:CBEC_rewritten} gives that $\frac{|\mathcal{D}(h)|}{M}> 1$ when
    \begin{align*}
    \left( 1-\frac{k}{k+1}A^{1/k} \right) \left(\frac{3}{1+\frac{3}{10}A^{2q}} \right) \left(\frac{1}{3} + \frac{C}{5}A^{1/3+q}\right) &> 1 \\
\left( 1-\frac{k}{k+1}A^{1/k} \right)\left(1 + \frac{3C}{5}A^{1/3+q}\right) &> 1 + \frac{3}{10}A^{2q} \\
\frac{3C}{5}A^{1/3+q}-\frac{k}{k+1}A^{1/k}-\frac{3}{10}A^{2q} - \frac{k}{k+1} \frac{3C}{5} A^{1/k+1/3+q} &> 0 \\
\frac{3C}{5} - \frac{k}{k+1}A^{\frac{1}{k}-\frac{1}{3}-q}-\frac{3}{10}A^{q-\frac{1}{3}} - \frac{k}{k+1} \frac{3C}{5} A^{1/k} &> 0\,.
    \end{align*}
    Since $\frac{1}{3} < q < \frac{1}{k}-\frac{1}{3}$, we see that the first term will dominate if $A$ is chosen small enough. Specifically, if we choose 
    \begin{equation*}
        A < \min \left\{  \left( \frac{k+1}{k} \frac{C}{5} \right)^{\frac{3k}{3-k-3kq}}, \left( \frac{2C}{3} \right)^{\frac{3}{3q-1}}, \left( \frac{k+1}{3k}  \right)^{k}\right\},
    \end{equation*}
    the condition is fulfilled. Rewriting this with $C:=\left(\frac{16\pi^2M^2}{9}\right)^{1/3}$ and combining with \eqref{eqn:Adef1}, we have that $h$ as defined in \eqref{eqn:hdef} fulfils the condition $\mathcal{D}(h)<0$ and $|\mathcal{D}(h)|>M$ when $R$ is given by \eqref{eqn:Rdef}, $V=A^q$ and $A$ fulfils
    \begin{equation*}
        A < \min \left\{1,  \left( \frac{3\sigma_{0}}{4\pi \sqrt{ 2 }} \right)^{\frac{1}{1+3q}}, \left( \frac{k+1}{5k} \left(\frac{16\pi^2M^2}{9} \right)^{1/3} \right)^{\frac{3k}{3-k-3kq}}, \left( \frac{128\pi^2M^2}{243} \right)^{\frac{1}{3q-1}}, \left( \frac{k+1}{3k}  \right)^{k}\right\}.
    \end{equation*}
\end{proof}

\section{Proof of Theorem \ref{thm:main_static}}
\label{sec:ProofTheorem}
Before proving the theorem, we give an outline of the main ideas and relate these to what is done in \cite[Section 7]{AndreassonKunze2025_ExistanceOfMinimizer}.

As in \cite{AndreassonKunze2025_ExistanceOfMinimizer}, the existence and uniqueness of minimiser to the problem in \cite{AndreassonKunze2023_SIAM} gives that
\begin{equation} \label{eqn:f0_epstilde_form}
    f_{0}(r, w, L) = \left( 1- \tilde{\varepsilon}(r)\, \mathcal{E} \right)_{+}^{k} \,,
\end{equation}
where $\tilde{\varepsilon}(r) =\varrho^{-1}(\rho_{0}(r))$. Specifically, this is \cite[(5.15)]{AndreassonKunze2023_SIAM} and \cite[(7.6)]{AndreassonKunze2025_ExistanceOfMinimizer}. For \eqref{eqn:f0_static_theorem}, we need to show that $\tilde{\varepsilon}\propto e^{\mu_{0}}$.

Again as in \cite{AndreassonKunze2025_ExistanceOfMinimizer}, this explicit form of $f_0$ can be used to derive a variational inequality from \cite[Lemma 6.1]{AndreassonKunze2025_ExistanceOfMinimizer}. 
We define
\begin{equation}\label{eqn:V0_def_cor}
    V_{0}(r):= \int_{r}^{\infty} e^{\lambda_{0}}\tilde{\varepsilon}(\lambda_{0}' + \mu_{0}') \,ds + e^{\lambda_{0}}\tilde{\varepsilon}\,,
\end{equation}
and the variational inequality shows that $\rho_0$ maximises the functional $\rho \mapsto \int V_0 \rho \,dx$ on the set of densities with total mass $M$ and  $0 \leq \rho \leq \sigma_0$. See Corollary \ref{cor:variational_ineq}.
Now suppose $\tilde{\varepsilon}$ is absolutely continuous with a.e. derivative $\tilde{\varepsilon}'$. Then since $\lim_{r\to\infty} e^{\lambda_0(r)}\tilde{\varepsilon}(r) = 1$,
\begin{equation*}
    V_{0}(r) =\int_{r}^{\infty} e^{\lambda_{0}}\tilde{\varepsilon}(\lambda_{0}' + \mu_{0}') \,ds +1 - \int_{r}^{\infty} e^{\lambda_{0}} \lambda_{0}' \, \tilde{\varepsilon} + e^{\lambda_{0}}\tilde{\varepsilon}' \,ds = 1 + \int_{r}^{\infty}e^{\lambda_{0}}(\tilde{\varepsilon}\mu_{0}' - \tilde{\varepsilon}') \,ds\,,
\end{equation*}
and if $V_{0} = \text{const.}$, we get that $\tilde{\varepsilon}' = \tilde{\varepsilon}\mu_{0}'$ a.e. which implies that $\tilde{\varepsilon} \propto e^{\mu_{0}}$ as sought. This should be compared to $U=\text{const.}$ in \cite[Corollary 7.4]{AndreassonKunze2025_ExistanceOfMinimizer}.

A key new part of the proof is Lemma \ref{lem:V0_const}, which uses a mass-transfer argument to show that there is a $\nu\in\R$ so that $V_{0} = \nu$ on $\{ r : 0 < \rho_{0}(r) < \sigma_{0} \}$. Recall that, by design, critical points of $\mathcal{D}$ are static solutions, so this is what we would expect intuitively.
Similar results are given in \cite[Lemmas 7.5-7.6]{AndreassonKunze2025_ExistanceOfMinimizer}, which show that $U=\text{const.}$ given certain conditions on $\rho_0$ staying away from the boundary in $\mathcal{A}$.

Using $\nu$, we construct a new function, $\vartheta$, which is absolutely continuous, strictly increasing and equal to $\tilde{\varepsilon}$ a.e. on $\{r : 0 < \rho_{0}(r) <\sigma_{0}\}$. Since the boundaries $\rho_0(r)\in\{0, \sigma_0\}$ are attained when $\tilde{\varepsilon}(r) \in \{1, \varepsilon_{\sigma_0}\}$, a projection of $\vartheta$ gives a continuous representative for $\tilde{\varepsilon}$. With this continuous representative we can redefine $f_0$ via $f_0 = (1 - \tilde{\varepsilon}\mathcal{E})_+^k$, which changes $f_0$ at most on a null set so all properties, in particular $\mathcal{D}(f_0)$, are unchanged. See Remark \ref{rem:continuousrep} below.

What remains is then to show that $0 < \rho_0(r) < \sigma_0$ on $[0, R_0)$. This follows by a relatively straightforward continuity and monotonicity argument since $\vartheta$ is strictly increasing. Specifically, we conclude in Theorem \ref{thm:static_firstpart} that there is an $r_{c} \in [0, R_{0})$ such that $f_{0}$ is static on $[r_{c}, R_{0}]$ and $\rho_{0}=\sigma_{0}$ on $[0, r_{c})$. Finally, the core region is excluded under the smallness condition in \eqref{eqn:beta_redshiftbound}. In other words, we show that \eqref{eqn:beta_redshiftbound} implies $\{r : \rho_0(r) = \sigma_0 \}= \emptyset$.

\begin{proof}[Proof of Theorem \ref{thm:main_static}]
    First, we prove some properties given that $f_0$ is of the particular form in \eqref{eqn:f0_epstilde_form}. The first is in principle just \cite[Lemma 8.1]{AndreassonKunze2025_ExistanceOfMinimizer}, and the second is a reformulation of the variational inequality in \cite[Lemma 6.1]{AndreassonKunze2025_ExistanceOfMinimizer}. Recall that $|v|=\sqrt{w^2 + L/r^2}$ and $\mathcal{E} = \sqrt{1+ |v|^2}=\sqrt{1+ w^2 + L/r^2}$. Moreover, since $f_0\in\mathcal{A}$, and is isotropic by \eqref{eqn:f0_epstilde_form}, we have that $p_0 \leq \rho_{0} / 3 \leq \sigma_{0}/3$. 

    \begin{lemma}\label{lem:integration_by_parts}
    For a.e. $r$, we have 
    \begin{equation}
        \frac{\pi}{r^{2}} \int_{\mathbb{R}} \int_{\mathbb{R}_{+}} \chi(f_{0})-f_{0} \,dLdw = - \tilde{\varepsilon} ( \rho_{0} + p_{0})\,.
    \end{equation}
    \end{lemma}
    \begin{proof}
        Recall that $\chi(s) = \frac{k}{k+1}s^{1+1/k}$, so $\chi'(s) = s^{1/k}$. Then, from \eqref{eqn:f0_epstilde_form},
        \begin{equation}\label{eqn:chiprime_-1}
            \chi'(f_{0}) - 1 = \left( 1- \tilde{\varepsilon} \mathcal{E}  \right)_{+}-1 = \begin{cases}
            -\tilde{\varepsilon}\mathcal{E}  &:\; |v|\leq \sqrt{ 1 / \tilde{\varepsilon}^2 -1 } \\
            -1 &: \, |v| \geq \sqrt{ 1 / \tilde{\varepsilon}^2 -1 } 
            \end{cases}\;\;,
        \end{equation}
        and
        \begin{equation*}
            \frac{d }{d w} \big[(\chi'(f_{0})-1)w\big] = \frac{d }{d w} \begin{cases}
            -\tilde{\varepsilon}\mathcal{E}w  &: |v|\leq \sqrt{ 1 / \tilde{\varepsilon}^2 -1 } \\
            -w  &:  |v| \geq \sqrt{ 1 / \tilde{\varepsilon}^2 -1 } 
            \end{cases}
            = \begin{cases}
            -\tilde{\varepsilon}\left[ \frac{w^2}{\mathcal{E}}+\mathcal{E} \right]  &: |v|\leq \sqrt{ 1 / \tilde{\varepsilon}^2 -1 } \\
            -1  &: |v| \geq \sqrt{ 1 / \tilde{\varepsilon}^2 -1 } 
            \end{cases}\;.
        \end{equation*}
        For fixed $(r, L)$, the support of $f_{0}(r, \cdot, L)$ is the interval $I_{r, L}= \left\{  w \in \mathbb{R} : |w|^{2} \leq \frac{1}{\tilde{\varepsilon}(r)^2} - 1 - \frac{L}{r^{2}} \right\}$. On this interval $f_{0}(r, \cdot, L)$ is absolutely continuous. Integration by parts (where the boundary terms disappear due to the compact support) gives
        \begin{align*}
            \frac{\pi}{r^{2}} \int_{\mathbb{R}} \int_{\mathbb{R}_{+}} \chi(f_{0})-f_{0} \,dLdw &= \frac{\pi}{r^{2}} \int_{\mathbb{R}_{+}} \int_{I_{r,L}} (\chi(f_{0})-f_{0}) \left( \frac{d }{d w} w \right)   \,dwdL \\
            &= -\frac{\pi}{r^{2}} \int_{\mathbb{R}_{+}} \int_{I_{r, L}} (\chi'(f_{0})-1)  \,  w  \frac{ \partial f_{0} }{ \partial w } \,dwdL \\
            &=\frac{\pi}{r^{2}} \int_{\mathbb{R}_{+}} \int_{I_{r, L}} \frac{d }{d w}[ (\chi'(f_{0})-1)  \,  w]  f_{0} \,dwdL  \\
            &=- \tilde{\varepsilon}\frac{\pi}{r^{2}} \int_{\mathbb{R}_{+}} \int_{I_{r, L}} \left( \frac{w^{2}}{\mathcal{E}} + \mathcal{E} \right)  f_{0} \,dwdL  \\
            &=- \tilde{\varepsilon}\frac{\pi}{r^{2}} \int_{\mathbb{R}_{+}} \int_{\mathbb{R}} \left( \frac{w^{2}}{\mathcal{E}} + \mathcal{E} \right)  f_{0} \,dwdL  \\
            &= - \tilde{\varepsilon}(p_{0} + \rho_{0})\,.
        \end{align*}
    \end{proof}
    \begin{remark}
        In more general terms, given a static solution $f=\phi(s)$, we define the Casimir function by $\chi'(s) = \phi^{-1}(s)$. By \eqref{eqn:f0_epstilde_form} we have $f_{0}=\phi(1-\tilde{\varepsilon}\mathcal{E})$, so $\chi'(f_{0})=(1-\tilde{\varepsilon}\mathcal{E})_+$ is immediate.
    \end{remark}
    \begin{corollary} \label{cor:variational_ineq}
        Let $\rho:\R_+ \to [0, \sigma_{0}]$ be measurable such that $4\pi\int_{\R_+} r^2 \rho \,dr =M$, then 
        \begin{equation}\label{eqn:variational_ineq}
            \int_{\R_+} r^2 \, V_{0}(\rho_{0}-\rho)\,dr \geq 0\,,    
        \end{equation}
        where $V_0(r)$ is as in \eqref{eqn:V0_def_cor}.
    \end{corollary}
    \begin{proof}
        From \cite[Lemma 6.1]{AndreassonKunze2025_ExistanceOfMinimizer}, we have for every $g\in \mathcal{A} \cap L^{1+1/k}(\R^3\times\R^3)$ that
        \begin{equation}\label{eqn:variational_lemma6.1}
            4\pi^{2} \int_{\R_+}\int_{\R}\int_{\R_+} \left[ e^{\lambda_{0}}(\chi'(f_{0})-1)(g-f_{0})+e^{3\lambda_{0}}(\chi(f_{0})-f_{0}) \frac{m_{g}-m_{0}}{r} \right]dLdwdr \geq 0 \,.
        \end{equation}
        Let $\delta>0$ and define $\varphi(\delta)= \frac{\pi}{r^{2}}\iint_{|v|\leq \delta} \mathcal{E} \,dLdw$ 
        and
        \begin{equation*}
            g(r, w, L) := \rho(r)  \frac{1}{\varphi(\delta)} \mathbf{1}_{\{|v|\leq\delta\}}(r, w, L)\,.    
        \end{equation*}
        Then $g$ is measurable, spherically symmetric and $\rho_{g} = \rho$ so $g \in \mathcal{A}$. Moreover, $0\leq g \leq \sigma_0/\varphi(\delta)$ and $\iint g \,dxdv \leq M$, so $g\in L^{1}\cap L^{\infty} \subset L^{1+1/k}(\R^3\times\R^3)$. By \eqref{eqn:chiprime_-1}, the first term is
        \begin{align*}
            4\pi^{2}&\int_{\mathbb{R}_{+}}\int_{\mathbb{R}}\int_{\R_{+}} \left[ e^{\lambda_{0}}(\chi'(f_{0})-1)(g-f_{0}) \right]dLdwdr   \\
            &=4\pi^{2}\int_{\mathbb{R}_{+}} e^{\lambda_{0}} \left( \iint_{|v|\leq \sqrt{ 1 / \tilde{\varepsilon}^{2} - 1 }} -\tilde{\varepsilon} \mathcal{E} (g-f_{0}) \,dLdw - \iint_{|v|\geq \sqrt{ 1 / \tilde{\varepsilon}^{2} - 1 }}g \,dLdw\right)dr \\
            &=4\pi^{2}\int_{\mathbb{R}_{+}} e^{\lambda_{0}}  \left( \tilde{\varepsilon} \iint_{|v|\leq \sqrt{ 1 / \tilde{\varepsilon}^{2} - 1 }}  \mathcal{E} f_{0} \,dLdw - \tilde{\varepsilon}\int_{\mathbb{R}}\int_{\mathbb{R}_{+}} \mathcal{E}g \,dLdw + \iint_{|v|\geq \sqrt{ 1 / \tilde{\varepsilon}^{2} - 1 }} (\tilde{\varepsilon}\mathcal{E}- 1)g \,dLdw\right)dr  \\
            &=4\pi\int_{\mathbb{R}_{+}}  e^{\lambda_{0}}\tilde{\varepsilon}(\rho_{0}-\rho) \,r^{2} \,dr  + 4\pi^{2}\int_{\mathbb{R}_{+}}   \iint_{ |v|\leq \delta} e^{\lambda_{0}} (\tilde{\varepsilon}\mathcal{E}- 1)_{+} g \,dLdwdr \\
            &=: 4\pi\int_{\mathbb{R}_{+}}  e^{\lambda_{0}}\tilde{\varepsilon}(\rho_{0}-\rho) \,r^{2} \,dr + T_{1} \,.\numberthis\label{eqn:variational_firstterm}
        \end{align*}
        For the second term, we use Lemma \ref{lem:integration_by_parts}, Fubini's theorem and the field equations in \eqref{eqn:mu0_lambda0_prime} to write
        \begin{align*}
            4\pi^{2}\int_{\mathbb{R}_{+}}&\int_{\mathbb{R}}\int_{\R_{+}}e^{3\lambda_{0}}(\chi(f_{0})-f_{0}) \frac{m_{g}-m_{0}}{r} dLdwdr \\
            &=4\pi \int_{\mathbb{R}_{+}}e^{3\lambda_{0}} \frac{m_{g}-m_{0}}{r} r^{2} \left( \frac{\pi}{r^{2}}\int_{\mathbb{R}}\int_{\R_{+}} \chi(f_{0})-f_{0} \, dLdw \right) dr  \\
            &= -4\pi \int_{\mathbb{R}_{+}}e^{3\lambda_{0}} \frac{m_{g}-m_{0}}{r} r^{2}  \tilde{\varepsilon}(\rho_{0}+p_{0}) dr  \\
            &= -4\pi\int_0^{\infty} e^{3\lambda_{0}(r)}   \tilde{\varepsilon} (\rho_{0}(r) + p_{0}(r)) r \left( \int_{0}^{r} 4\pi s^{2}(\rho(s)-\rho_{0}(s))\,ds \right)  dr  \\
            &=  -4\pi\int_{0}^{\infty} \left( \int_{s}^\infty 4\pi e^{3\lambda_{0}(r)}   \tilde{\varepsilon} (\rho_{0}(r) + p_{0}(r)) r \,dr \right)  s^{2}(\rho(s)-\rho_{0}(s))\,ds  \\
            &= -4\pi\int_{0}^{\infty} \left( \int_{s}^\infty e^{\lambda_{0}(r)}   \tilde{\varepsilon} (\mu_{0}'+\lambda_{0}')  \,dr \right)  s^{2}(\rho(s)-\rho_{0}(s))\,ds \\
            &= - 4\pi \int_{\mathbb{R}_{+}} (V_{0}(s)- e^{\lambda_{0}(s)}\tilde{\varepsilon}(s))(\rho(s)-\rho_{0}(s)) s^{2}\,ds\\
            &= 4\pi \int_{\mathbb{R}_{+}} (V_{0}- e^{\lambda_{0}}\tilde{\varepsilon})(\rho_{0}-\rho) r^{2}\,dr\,. \numberthis\label{eqn:variational_secondterm}
        \end{align*}
        Note that the use of Fubini's theorem is justified due to the total mass constraint and boundedness of $e^{3\lambda_0}\tilde{\varepsilon}(\rho_0 + p_0) r$ with support in $[0, R_0]$.
        Adding \eqref{eqn:variational_firstterm} and \eqref{eqn:variational_secondterm} into \eqref{eqn:variational_lemma6.1} we get
        \begin{equation*}
            0\leq 4\pi \int_{\R_{+}} r^{2} \, V_{0}(\rho_{0}-\rho)\,dr + T_{1}\,.        
        \end{equation*}
        For the error term, we have by \eqref{eqn:explambda_bounds}, $\tilde{\varepsilon}\leq 1$, $\sqrt{1+t} \leq 1+t/2$ and $g\in\mathcal{A}$ that
        \begin{align*}
            T_{1} &= 4\pi^{2} \int_{\mathbb{R}_{+}}   \iint_{|v|\leq \delta} e^{\lambda_{0}} (\tilde{\varepsilon}\mathcal{E}- 1)_{+} g \,dLdwdr \\
            &\leq c_{\beta} \left(\sqrt{ 1+\delta^{2} } - 1\right) 4\pi^{2}\int_{\mathbb{R}_{+}}   \iint_{|v|\leq \delta}  g \,dLdwdr \\
            &\leq c_{\beta}\left( 1+ \frac{\delta^{2}}{2}  - 1 \right) 4\pi^{2}\int_{\mathbb{R}_{+}}   \iint_{|v|\leq \delta}  \mathcal{E}g \,dLdwdr \\
            &=c_{\beta} \frac{\delta^{2}}{2}M\,,
        \end{align*}
        so letting $\delta \to 0$ gives the desired result. 
    \end{proof}

    \begin{remark}
        This is in principle a reformulation of \cite[Corollary 7.4]{AndreassonKunze2025_ExistanceOfMinimizer} in terms of energy densities instead of functions in $\mathcal{A}$. Let $g \in \mathcal{A}$ and let $\rho = \rho_{g}$ in Corollary \ref{cor:variational_ineq}. If $\supp{g} \subseteq \supp{f_0}$, \eqref{eqn:variational_ineq} reduces to \cite[(7.9)]{AndreassonKunze2025_ExistanceOfMinimizer}. 
    \end{remark}

    As explained in the proof outline, we wish to show that $V_0$ is constant so that $\tilde{\varepsilon}\propto e^{\mu_{0}}$. This is the content of the following lemma.

    \begin{lemma}\label{lem:V0_const}
        There is a $\nu \in \mathbb{R}$ such that
        \begin{align*}
            V_{0} = \nu \;\; &\text{ a.e. on }\;\; \{r :  0 < \rho_{0}(r) <\sigma_{0} \}, \\
            V_{0} \geq \nu \;\; &\text{ a.e. on }\;\; \{r  : \rho_{0}(r) = \sigma_{0} \}, \\
            V_{0} \leq \nu \;\; &\text{ a.e. on }\;\; \{r  :   \rho_{0}(r) = 0 \}.
        \end{align*} 
    \end{lemma}
    \begin{proof}
        First, $V_0$ is bounded since $1 \leq e^{\lambda_{0}} \leq c_{\beta}$, $\varepsilon_{\sigma_{0}} \leq \tilde{\varepsilon}\leq 1$, $3p_{0} \leq \rho_{0} \leq \sigma_{0}$ and $\text{supp}(\rho_0 + p_0) \subset[0, R_{0}]$ (cf. \eqref{eqn:V0_def_cor} and \eqref{eqn:mu0_lambda0_prime}).
        Let $0< \delta < \sigma_{0}/2$, and define $A_{\delta}:= \{ r : \rho_{0}(r) \leq \sigma_{0}-\delta \}$ and $B_{\delta}:=\{ r : \rho_{0}(r) \geq \delta \}$. Note that $|A_{\delta}|>0$ since $[R_{0}, \infty) \subset A_{\delta}$ up to a null set. Moreover, since $M>0$, we must have that $|B_{\delta}|>0$ for $\delta$ small enough. Now let $\tilde{A} \subset A_{\delta}$ and $\tilde{B}\subset B_{\delta}$ be bounded and of positive measure. Define
        \begin{equation*}
            |\tilde{A}|_* := 4\pi \int_{\tilde{A}}r^{2}\,dr, \; |\tilde{B}|_* := 4\pi \int_{\tilde{B}}r^{2}\,dr\,,        
        \end{equation*}
        and take $\tau := \delta \min \{ |\tilde{A}|_*, |\tilde{B}|_* \}$. Let 
        \begin{equation*}
            \rho = \rho_{0} + \tau \left( \frac{\mathbf{1}_{\tilde{A}}}{|\tilde{A}|_*} - \frac{\mathbf{1}_{\tilde{B}}}{|\tilde{B}|_*}\right)\,,        
        \end{equation*}
        so that
        \begin{equation*}
            4\pi\int_{\mathbb{R}_{+}}r^{2} \rho \,dr = 4\pi\int_{\mathbb{R}_{+}}r^{2} \rho_{0} \,dr + \frac{\tau}{|\tilde{A}|_*}4\pi\int_{\tilde{A}}r^{2} \,dr - \frac{\tau}{|\tilde{B}|_*}4\pi\int_{\tilde{B}}r^{2} \,dr = M + \tau - \tau = M\,.
        \end{equation*}
        Additionally, we claim that $0 \leq \rho(r) \leq \sigma_{0}$ a.e. We consider the possible values of $r$ separately.
        \begin{itemize}
            \item If $r \in \tilde{A}\cap \tilde{B}$, then $\rho_{0}(r) \in[\delta, \sigma_{0}-\delta]$ and we add $\tau\left( \frac{1}{|\tilde{A}|_*} - \frac{1}{|\tilde{B}|_*}\right) \in [-\delta, \delta]$.
            \item If $r \in \tilde{A}\setminus \tilde{B}$, then $\rho_{0}(r) \in[0, \sigma_{0}-\delta]$ and we add $\tau  \frac{1}{|\tilde{A}|_*} \in [0, \delta]$.
            \item If $r \in \tilde{B}\setminus \tilde{A}$, then $\rho_{0}(r) \in[\delta, \sigma_{0}]$ and we add $- \tau  \frac{1}{|\tilde{B}|_*} \in[-\delta, 0]$.
            \item If $r \not\in \tilde{A}\cup\tilde{B}$, then $\rho_{0}(r) \in [0, \sigma_{0}]$ and we add nothing.
        \end{itemize}
        In all cases, we get that $\rho(r) \in [0, \sigma_{0}]$. Hence, we can apply Corollary \ref{cor:variational_ineq} to get
        \begin{equation*}
            0 \leq \int_{\mathbb{R}^3} V_0(\rho_{0}-\rho)\,dx = -\tau \int_{\mathbb{R}^3} V_0 \left( \frac{\mathbf{1}_{\tilde{A}}}{|\tilde{A}|_*} - \frac{\mathbf{1}_{\tilde{B}}}{|\tilde{B}|_*}\right) \,dx\,,
        \end{equation*}
        which implies
        \begin{equation}\label{eqn:essup_essinf}
            \text{avg}_{\tilde{A}} V_0:=\frac{4\pi}{|\tilde{A}|_*}\int_{\tilde{A}} r^2 V_0 \,dr \leq \frac{4\pi}{|\tilde{B}|_*}\int_{\tilde{B}} r^2 V_0 \,dr =: \text{avg}_{\tilde{B}} V_0 \,.    
        \end{equation}
        In words, the average of $V_{0}$ over any (positive bounded measure) subset of $A_{\delta}$ is at most the average of $V_{0}$ over any (positive bounded measure) subset of $B_{\delta}$. So, $V_{0}$ is at least as large a.e. on $B_{\delta}$ as a.e. on $A_{\delta}$. To be more precise, we formulate the following claim.\\
        Claim: For every $z \in \mathbb{R}$, at least one of the following holds true:
        \begin{itemize}
            \item $A_{\delta} \cap \{ r : V_0  > z \}$ has zero measure.
            \item $B_{\delta} \cap \{ r : V_0  < z \}$ has zero measure.
        \end{itemize}
        Suppose not. Then for $R$ large enough the sets $\tilde{A}:= A_{\delta} \cap \{ r : V_0  > z \} \cap \{  r \leq R \}$ and $\tilde{B}:=B_{\delta} \cap \{ r : V_0  < z \} \cap \{ r \leq R \}$ have positive bounded measure and
        \begin{equation*}
            \text{avg}_{\tilde{B}} V_0 < z < \text{avg}_{\tilde{A}} V_0\,,        
        \end{equation*}
        which contradicts \eqref{eqn:essup_essinf} and proves the claim.
    
        In addition, for each $\delta$ there is a turning point between the two cases. We define
        \begin{equation*}
            \nu_{\delta} := \sup \{ z :  |A_{\delta} \cap \{ r : V_0  > z \}| > 0 \}\,,        
        \end{equation*}
        and note that the supremum is taken over a non-empty set and that $\nu_\delta \leq \sup V_0 < \infty$. The definition of supremum gives $|A_{\delta}\cap \{ r : V_0  > \nu_{\delta} \}| = 0$ and so 
        \begin{equation}\label{eqn:V0_leq_nu}
            V_0 \leq \nu_{\delta} \text{ a.e. on } A_{\delta}\,.        
        \end{equation}
        Similarly, by approaching the supremum by a sequence, the claim gives that $|B_{\delta} \cap \{ r : V_0  < \nu_{\delta} \}| = 0$ and thus 
        \begin{align}\label{eqn:V0_geq_nu}
            V_0 \geq \nu_{\delta} \text{ a.e. on } B_{\delta}\,.
        \end{align}

        Observe that if $\delta_{2}\leq\delta_{1}$, then clearly $A_{\delta_{1}} \subseteq A_{\delta_{2}}$, $B_{\delta_{1}} \subseteq B_{\delta_{2}}$ and $\nu_{\delta_{2}}\geq\nu_{\delta_{1}}$ since we relax the constraints in the set. Moreover, $\nu_\delta$ is bounded by $\sup V_0$, so we may define
        \begin{equation*}
            \nu :=  \sup_{\delta>0} \nu_{\delta} = \lim_{\delta \searrow 0} \nu_{\delta} = \sup \{ z :  |\{ r : \rho_{0} < \sigma_{0},\, V_0  > z \}| > 0 \} < \infty \,.
        \end{equation*}
        We now pass to the limit $\delta \to 0$ in \eqref{eqn:V0_geq_nu} and \eqref{eqn:V0_leq_nu}. By \eqref{eqn:V0_leq_nu}, we have $V_0 \leq \nu_\delta \leq \nu$ a.e. on $A_\delta$ for all $\delta$ so
        \begin{equation} \label{eqn:V0_leq_nu_2}
            V_0 \leq \nu \;\text{ a.e. on } \bigcup_n A_{1/n} =  \{ r : \rho_{0}(r) < \sigma_{0} \} \supset \{ r : \rho_{0}(r)=0 \}\,.
        \end{equation}
        For \eqref{eqn:V0_geq_nu}, let $n\in \N$ be such that $0 < 1/n < \delta$. Apply \eqref{eqn:V0_geq_nu} with $1/n$, then $V_0 \geq \nu_{1/n}$ a.e. on $B_{1/n} \supseteq B_{\delta}$. Now, let $n\to\infty$, then $V_0 \geq \nu$ a.e. on $B_\delta$. This is true for any $\delta$ and, hence, \eqref{eqn:V0_geq_nu} gives
        \begin{equation} \label{eqn:V0_geq_nu_2}
            V_0 \geq \nu \;\text{ a.e. on } \bigcup_n B_{1/n} =  \{ r : 0 < \rho_{0}(r) \} \supset \{ r : \rho_{0}(r)=\sigma_{0} \}\,.
        \end{equation}
        The assertion follows from \eqref{eqn:V0_leq_nu_2} and \eqref{eqn:V0_geq_nu_2}, and the combination of them.
    \end{proof}

    Now, let $\nu$ be as in Lemma \ref{lem:V0_const} and define
    \begin{equation}\label{eqn:vartheta}
        \vartheta(r) := -e^{-\lambda_{0}}\int_{r}^{\infty} e^{\lambda_{0}}\tilde{\varepsilon}(\lambda_{0}' + \mu_{0}') \,ds + e^{-\lambda_{0}}\nu = -e^{-\lambda_{0}}(V_{0} - \nu) + \tilde{\varepsilon} \,.
    \end{equation}
    Note that this is a pointwise defined function on $[0, \infty)$. We show in the following lemma that it is locally Lipschitz continuous and thus, in particular, locally absolutely continuous.
    \begin{lemma}\label{lem:vartheta_continuous}
        $\lambda_{0}, \mu_{0}$ and $\vartheta$ are locally Lipschitz continuous on $[0, \infty)$ and for a.e. $r$,
        \begin{equation}\label{eqn:vartheta_prime}
            \vartheta' = - \lambda_{0}' \vartheta + \tilde{\varepsilon}(\mu_{0}' + \lambda_{0}')\,.    
        \end{equation}
    \end{lemma}
    \begin{proof}
        Since $0\leq\rho_0\leq\sigma_0$ a.e. and $\int 4\pi r^2 \rho_0(r) \,dr = M$, we have that $4\pi r^2 \rho_0 \in L^1(\R_+)\cap L^\infty_\text{loc}(\R_+)$ and $m_0$ is locally Lipschitz continuous with a.e. derivative $m_0' = 4\pi r^2 \rho_0(r)$. Moreover, if $0<a<b$, $r\mapsto 1/r$  is smooth on $[a, b]$ so $m_0/r$ is absolutely continuous with a.e. derivative $(m_0/r)' = 4\pi r\rho_0 - m_0/r^2$, which is bounded by $\frac{16\pi}{3}\sigma_0 b$ on $[a, b]$. Extending $m_0/r$ by $0$ at $r=0$, we get that $m_0/r$ is Lipschitz on $[0, b]$ for every $b$.

        Since $m_{0} / r \leq \beta$, also $\lambda_0 = -\frac{1}{2}\ln(1-2m_0/r)$ is locally Lipschitz on $[0, \infty)$. Its a.e. derivative is bounded on bounded intervals since
        \begin{equation*}
            |\lambda_{0}'| = e^{2\lambda_{0}}\left| 4\pi r \rho_{0} - \frac{m_{0}}{r^{2}}\right| \leq c_{\beta}^{2}\left( 4\pi r \sigma_{0} + \frac{4\pi}{r^{2}} \int_{0}^{r}s^{2} \sigma_{0} \,ds  \right) = c_{\beta}^2 \sigma_{0} r \frac{16\pi}{3}\,.
        \end{equation*}
        A similar bound holds a.e. for $\mu_{0}'$ in \eqref{eqn:mu0_lambda0_prime} since $p_{0} \leq \rho_{0} / 3 \leq \sigma_{0} / 3$. Furthermore, since $m_0 = M$ on $[R_0, \infty)$, $\mu_{0}' \in L^{1}(\R_+)$ and $\mu_0$ as defined in \eqref{eqn:mu0_lambda0_def} is locally Lipschitz.
        
        For $\vartheta$, we have a.e. that $e^{\lambda_{0}}\tilde{\varepsilon}(\lambda_{0}' + \mu_{0}') = 4\pi r e^{3\lambda_0} \tilde{\varepsilon}(\rho_0 + p_0)\leq \frac{16\pi}{3}c_\beta^3\sigma_0 R_0 \indicator_{[0, R_0]} \in L^1(\R_+) \cap L^\infty(\R_+)$. Hence, $\int_0^{r} e^{\lambda_{0}}\tilde{\varepsilon}(\lambda_{0}' + \mu_{0}') \,ds$ is Lipschitz and $\vartheta$ is locally Lipschitz since it is the product of two locally Lipschitz functions. For the derivative, we get a.e. 
        \begin{align*}
            \vartheta' &= -\lambda_{0}' (-e^{-\lambda_{0}})\int_{r}^{\infty} e^{\lambda_{0}}\tilde{\varepsilon}(\lambda_{0}' + \mu_{0}') \,ds - e^{-\lambda_{0}}(-e^{\lambda_{0}}\tilde{\varepsilon}(\lambda_{0}'+\mu_{0}')) +(-\lambda_{0}')e^{-\lambda_{0}}\nu \\
            &=-\lambda_{0}'\vartheta + \tilde{\varepsilon}(\lambda_{0}'+\mu_{0}')\,,
        \end{align*}
        as claimed. 
    \end{proof}

    \begin{proposition}\label{prop:continuous_representation}
        Let $T$ be the nearest point projection of $\R$ onto $[\varepsilon_{\sigma_0}, 1]$, i.e. 
        \begin{equation*}
        T(s) := \begin{cases}
        1\,, & s\geq 1 \\
        s\,, & \varepsilon_{\sigma_{0}} <  s < 1 \\
        \varepsilon_{\sigma_{0}}\,, & s\leq \varepsilon_{\sigma_{0}}
        \end{cases}\;,
        \end{equation*}
        then for a.e. $r$ we have $\tilde{\varepsilon} = T \circ \vartheta$ and $\rho_{0}=\varrho \circ T \circ \vartheta$. In particular, $\tilde{\varepsilon}$ and $\rho_{0}$ have continuous representatives $T \circ \vartheta$ and $\varrho \circ T \circ \vartheta$.
    \end{proposition}
    \begin{proof}
        This follows by \eqref{eqn:vartheta} and Lemma \ref{lem:V0_const}. Let $r \in [0, \infty)$ be such that $\rho_0(r)\in[0, \sigma_0]$, which is true for a.e. $r$. Then exactly one of the following occurs:
        \begin{itemize}
            \item If $\rho_0(r) = 0$, we have $\tilde{\varepsilon}(r) = 1$  and $V_{0} - \nu \leq 0$, so $\vartheta \geq \tilde{\varepsilon} = 1$ and $T \circ \vartheta = 1 = \tilde{\varepsilon}(r)$.
            \item If $0 < \rho_0(r) < \sigma_{0}$, we have $\tilde{\varepsilon}(r)\in(\varepsilon_{\sigma_{0}}, 1)$ and $V_{0} - \nu = 0$, so $\vartheta = \tilde{\varepsilon}\in(\varepsilon_{\sigma_{0}}, 1)$ and $T \circ \vartheta = \tilde{\varepsilon}(r)$.
            \item If $\rho_0(r) = \sigma_{0}$, we have $\tilde{\varepsilon} = \varepsilon_{\sigma_{0}}$ and $V_{0} - \nu \geq 0$, so $\vartheta \leq \tilde{\varepsilon} = \varepsilon_{\sigma_{0}}$ and $T \circ \vartheta = \varepsilon_{\sigma_{0}}= \tilde{\varepsilon}(r)$.
        \end{itemize}
        Hence, $\tilde{\varepsilon}(r) = T(\vartheta(r))$ and by extension $\rho_0(r)=\varrho(\tilde{\varepsilon}(r))=\varrho(T(\vartheta(r)))$ for a.e. $r\in [0, \infty)$. Continuity follows from continuity of $\vartheta, T$ and $\varrho$. 
    \end{proof}

    \begin{remark}\label{rem:continuousrep}
        The continuous representative $\tilde{\varepsilon} = T \circ \vartheta$ in the above proposition would by \eqref{eqn:f0_epstilde_form} change $f_{0}$ at most on a set of zero measure. Hence, also this new $f_{0}$ would be a minimiser with $\mathcal{D}(f_{0})=I$. From now on we use this continuous representative of $\tilde{\varepsilon}$ to define $f_0$. Note that any of the properties related to $f_0$ would change at most on a null set, so in particular, all the previous results and defined quantities are unchanged.
    \end{remark}

    We are now in position to prove the main part of Theorem \ref{thm:main_static}.
    \begin{theorem} \label{thm:static_firstpart} \hspace{0.1cm}
        \begin{enumerate}[a)]
            \item $\vartheta$ is strictly increasing and $\vartheta(R_{0})=1$. $\rho_{0}$ is non-increasing, $\rho_{0}>0$ on $[0, R_{0})$, and $\nu=e^{-\mu_{0}(R_{0})}$.
            \item If $\vartheta(0)\leq \varepsilon_{\sigma_{0}}$, let $r_{c}\in[0, R_{0})$ be the unique point such that $\vartheta(r_{c})=\varepsilon_{\sigma_{0}}$. Else, let $r_{c}=0$. Then 
            \begin{equation*}
                \{r : \rho_{0} = \sigma_{0} \} = \begin{cases}
                \emptyset, &\vartheta(0)> \varepsilon_{\sigma_{0}} \\
                [0, r_{c}], & \vartheta(0)\leq \varepsilon_{\sigma_{0}}
                \end{cases}
                \quad \text{ and } \quad 
                \vartheta(r) = e^{\mu_{0}(r)-\mu_{0}(R_{0})} \text{ for } r\geq r_{c}    \,.
            \end{equation*}
            \item The minimiser is of the form \begin{equation*}
                    f_{0}(r, w, L) = \begin{cases}
                    (1-\varepsilon_{\sigma_{0}}\mathcal{E})_{+}^{k} \;, & r \in [0, r_{c}) \\
                    (1- e^{\mu_{0}(r)-\mu_{0}(R_{0})} \mathcal{E})_{+}^{k} \;, & r \in [r_{c}, \infty)
                    \end{cases}\;\;.
                \end{equation*}
        \end{enumerate}
    \end{theorem}
    Before presenting the proof, we illustrate the situation schematically in Figure \ref{fig:sketch_of_theorem}. To the left, we sketch $\vartheta(r)$ and $\tilde{\varepsilon}(r)$, and to the right $\rho_0(r)$.

    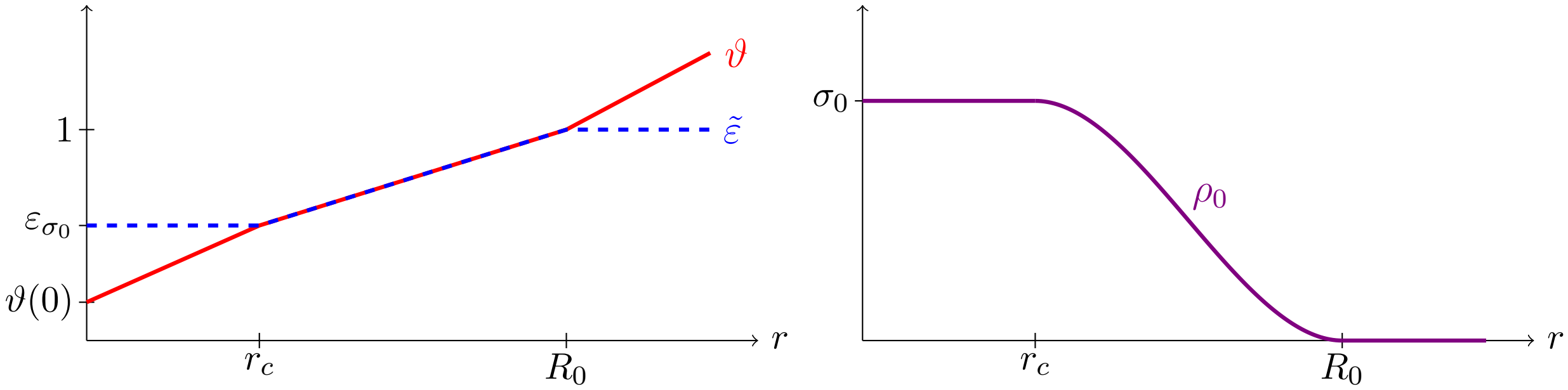
\begin{figure}[H]
        \centering
        \begin{minipage}{0.49\textwidth}
            \centering
            \begin{tikzpicture}[scale=1.0] 
                \draw[->] (0,0) -- (7,0) node[right] {$r$}; 
                \draw[->] (0,0) -- (0,3.5); 
                \def\rc{1.8} \def\Rzero{5.0} \def\epssigma{1.2} \def\thetazero{0.4} 
                \draw (-0.08,\thetazero) -- (0.08,\thetazero); \node[left] at (0,\thetazero) {$\vartheta(0)$}; 
                \draw (-0.08,\epssigma) -- (0.08,\epssigma); \node[left] at (0,\epssigma) {$\varepsilon_{\sigma_0}$}; 
                \draw (\rc,0.08) -- (\rc,-0.08); \node[below] at (\rc,0) {$r_c$}; 
                \draw (\Rzero,0.08) -- (\Rzero,-0.08); \node[below] at (\Rzero,0) {$R_0$}; 
                \draw[red, very thick] (0,\thetazero) -- (\rc,\epssigma) -- (\Rzero,2.2) -- (6.5,3.0) node[right] {\large $\vartheta$}; 
                \draw[blue, dashed, very thick] (0,\epssigma) -- (\rc,\epssigma) -- (\Rzero,2.2) -- (6.5,2.2); \node[right,blue] at (6.5,2.2) {\large $\tilde{\varepsilon}$}; 
                \draw (-0.08,2.2) -- (0.08,2.2); \node[left] at (0,2.2) {$1$}; 
            \end{tikzpicture}
        \end{minipage}
        \hfill
        \begin{minipage}{0.49 \textwidth}
            \centering
            \begin{tikzpicture}[scale=1.0] 
                \draw[->] (0,0) -- (7,0) node[right] {$r$}; \draw[->] (0,0) -- (0,3.5); 
                \def\rc{1.8} \def\Rzero{5.0} \def\sig{2.5} 
                \draw (\rc,0.08) -- (\rc,-0.08); \node[below] at (\rc,0) {$r_c$}; 
                \draw (\Rzero,0.08) -- (\Rzero,-0.08); \node[below] at (\Rzero,0) {$R_0$}; 
                \draw (-0.08,\sig) -- (0.08,\sig); \node[left] at (0,\sig) {$\sigma_0$}; 
                \draw[violet, very thick] (0,\sig) -- (\rc,\sig); 
                \draw[violet, very thick, samples=100, domain=\rc:\Rzero] plot (\x, {\sig*(2*((\x-\rc)/(\Rzero-\rc))^3 -3*((\x-\rc)/(\Rzero-\rc))^2 +1)}); 
                \draw[violet, very thick] (\Rzero,0) -- (6.5,0); \node[violet,right] at (3.3,1.5) {\large $\rho_0$}; 
            \end{tikzpicture}
        \end{minipage}
        \caption{Schematic illustration of Theorem \ref{thm:static_firstpart} in the situation where $\vartheta(0)<\varepsilon_{\sigma_0}$.}
        \label{fig:sketch_of_theorem}
    \end{figure}
    \begin{proof}\hspace{0.1cm}
        \begin{enumerate}[a)]
            \item First, we claim that $\vartheta$ is non-decreasing.
            \begin{itemize}
                \item On $\{ r: \vartheta(r) <\varepsilon_{\sigma_{0}} \}$, we have by Proposition \ref{prop:continuous_representation} that $\tilde{\varepsilon}=\varepsilon_{\sigma_{0}}$ and $\rho_{0}=\sigma_{0}$. Hence, by Lemma \ref{lem:vartheta_continuous} we have a.e.
                \begin{equation*}
                    \vartheta' = \varepsilon_{\sigma_{0}} \mu_{0}' + (\varepsilon_{\sigma_{0}}-\vartheta) \lambda_{0}'\,.
                \end{equation*}
                Note that $\mu_{0}'\geq 0$ is immediate from \eqref{eqn:mu0_lambda0_prime} for any $r$. For $\lambda_{0}'$, we use $\rho_0=\sigma_0$ and $m_0 \leq 4\pi\sigma_0r^{3}/3$
                \begin{equation*}
                    \lambda_{0}' = e^{2\lambda_{0}}\left( 4\pi r \rho_{0} - \frac{m_{0}}{r^{2}} \right) \geq e^{2\lambda_{0}}\left( 4\pi r\sigma_{0} - \frac{4\pi}{3} \sigma_{0}r  \right)\geq 0\,.
                \end{equation*}
                Since $\vartheta < \varepsilon_{\sigma_0}$, we have $\vartheta'\geq 0$ a.e.
                \item On $\{ r: \varepsilon_{\sigma_{0}} \leq \vartheta \leq 1 \}$, we have by Proposition \ref{prop:continuous_representation} that $\tilde{\varepsilon}=\vartheta$. By Lemma \ref{lem:vartheta_continuous}, then $\vartheta' = \tilde{\varepsilon}\mu_{0}'=\vartheta \mu_{0}'\geq 0$ a.e.
                \item On $\{ r: \vartheta > 1 \}$, we have by Proposition \ref{prop:continuous_representation} that $\tilde{\varepsilon}=1$ and so $\rho_{0}=p_{0} =0$. In particular, by \eqref{eqn:mu0_lambda0_prime}, we have $\mu_{0}' = -\lambda_{0}'$. Lemma \ref{lem:vartheta_continuous} then gives $\vartheta' = \mu_{0}'\vartheta\geq 0$ a.e.
            \end{itemize}
            Since $\vartheta$ is locally Lipschitz continuous by Lemma \ref{lem:vartheta_continuous}, it is in particular absolutely continuous, and since $\vartheta'\geq 0$ a.e., it is thus non-decreasing.

            Next, we use continuity of $\vartheta$ to deduce the stated properties. On $(R_{0}, \infty)$ we have that $\rho_{0}=0$ a.e. By Proposition \ref{prop:continuous_representation}, we must thus have that $\vartheta\geq 1$ a.e. there and by continuity this holds for all of $[R_{0}, \infty)$.
            Now, let $r\in[0, R_{0})$. By definition of $R_{0}$ there is a subset $A\subset(r, R_{0})$ with positive measure such that $\rho_{0}>0$ on $A$. By Proposition \ref{prop:continuous_representation}, $\vartheta < 1$ on all such subsets $A$. Since $\vartheta$ is non-decreasing and continuous we get that $\vartheta < 1$ on $[0, R_{0})$, $\vartheta(R_{0}) = 1$ and $\vartheta\geq 1$ on $[R_{0}, \infty)$.

            In addition, $\vartheta< 1$ on $[0, R_{0})$ implies that $\rho_{0}>0$ on $[0, R_{0})$ by Proposition \ref{prop:continuous_representation}.
            Hence, on $(0, \infty)$, we have that $m_{0}>0$ and thus $\mu_0'>0$ a.e. by \eqref{eqn:mu0_lambda0_prime}. By the proof of the claim, it follows that $\vartheta'>0$ a.e. and $\vartheta$ is strictly increasing. Proposition \ref{prop:continuous_representation} gives that $\tilde{\varepsilon}$ is non-decreasing and that $\rho_{0} = \varrho(\tilde{\varepsilon})$ is non-increasing.

            Finally, on $[R_{0}, \infty)$ we have that $\tilde{\varepsilon}=1$, so $\rho_{0}=p_{0}=0$, $V_{0}=e^{\lambda_{0}}\tilde{\varepsilon}$ and $\vartheta=e^{-\lambda_{0}}\nu$. In particular, $1=\vartheta(R_{0})=e^{-\lambda_{0}(R_{0})}\nu$, which gives $\nu=e^{\lambda_{0}(R_{0})}$. Moreover, for $r\geq R_0$, we have by \eqref{eqn:mu0_lambda0_prime} that $\mu_0'(r) = -\lambda_0'(r)$.
            Since $\lim_{r\to\infty}\mu_0(r)= 0 = \lim_{r\to\infty}\lambda_0(r)$, then $\mu_0(r) = - \lambda_0(r)$ and thus $\nu=e^{-\mu_{0}(R_{0})}$.

            \item From Proposition \ref{prop:continuous_representation}, we have that $\{r : \rho_0(r) = \sigma_{0} \} = \{ r : \vartheta(r) \leq \varepsilon_{\sigma_{0}} \}$. By a), $\vartheta$ is continuous and strictly increasing with $\vartheta(R_0)=1 > \varepsilon_{\sigma_{0}}$, so if $\vartheta(0)>\varepsilon_{\sigma_{0}}$, $\{ r : \vartheta(r) \leq \varepsilon_{\sigma_{0}} \}= \emptyset$. This proves the first part.
            
            On $[r_{c}, \infty)$, we have by monotonicity and the definition of $r_{c}$ that $\vartheta(r)\geq \varepsilon_{\sigma_{0}}$. By the proof of the claim, then $\vartheta'=\vartheta \mu_{0}'$ a.e. and by Lemma \ref{lem:vartheta_continuous}, $\vartheta e^{-\mu_0}$ is locally Lipschitz, with a.e. derivative $(\vartheta e^{-\mu_0})' = e^{-\mu_0}(\vartheta' - \vartheta\mu_0') = 0$. Hence, $\vartheta e^{-\mu_0} = \text{const.}$, and since $\vartheta(R_{0})=1$, we conclude that $\vartheta(r)=e^{\mu_0(r)-\mu_{0}(R_{0})}$.

            \item The cases are:
            \begin{itemize}
                \item If $r \in [0, r_{c})$, we have that $\vartheta(r)\leq \varepsilon_{\sigma_{0}}$ so that $\tilde{\varepsilon}(r)=\varepsilon_{\sigma_{0}}$ by Proposition \ref{prop:continuous_representation}.
                \item If $r \in [r_{c}, R_{0})$, we have that $\vartheta(r) = \tilde{\varepsilon}(r)$ by Proposition \ref{prop:continuous_representation} and from b) we get $\tilde{\varepsilon}(r)=e^{\mu_{0}(r)-\mu_{0}(R_{0})}$.
                \item If $r\in[R_{0}, \infty)$, we have that $\vartheta(r)\geq 1$ so that $\tilde{\varepsilon}(r)=1$ and $f_{0}(r, \cdot, \cdot) = 0$.
            \end{itemize}
            This inserted in \eqref{eqn:f0_epstilde_form} yields the desired result.
        \end{enumerate}
    \end{proof}

    What remains in Theorem \ref{thm:main_static} is to exclude the core region, for which we need the following lemma.

    \begin{lemma}\label{lem:smallness_lemma}
        If $0\leq\rho\leq \sigma_{0}$ and $4\pi \int_{0}^{\infty} r^{2} \rho \,dr= M$, then
        \begin{equation*}
            4\pi \int_{0}^{\infty} r \rho \,dr \leq \frac{3}{2}\left( \frac{4\pi \sigma_{0}}{3} \right)^{1/3} M^{2/3} \leq \frac{3}{2} \beta\,.
        \end{equation*}
    \end{lemma}
    \begin{proof}
        Let $\tilde{r}=\left( \frac{3M}{4\pi \sigma_{0}} \right)^{1/3}$ and $\tilde{\rho}=\sigma_{0} \mathbf{1}_{\{ r \leq \tilde{r} \}}$. Then $4\pi\int_{0}^{\infty} r^{2}\tilde{\rho}\,dr = \frac{4\pi \tilde{r}^3\sigma_{0}}{3}= M$. 
        Moreover, if $r\leq \tilde{r}$, then $(\rho-\tilde{\rho})\leq 0$ and $\left( \frac{1}{r}-\frac{1}{\tilde{r}} \right)\geq 0$, and if $r> \tilde{r}$, then $(\rho-\tilde{\rho})=\rho\geq 0$ and $\frac{1}{r}-\frac{1}{\tilde{r}}\leq 0$. Hence, for all $r>0$
        \begin{equation*}
            (\rho-\tilde{\rho})\left( \frac{1}{r}-\frac{1}{\tilde{r}} \right) \leq 0 \implies \frac{\rho}{r}\leq \frac{\tilde{\rho}}{r} + \frac{\rho-\tilde{\rho}}{\tilde{r}}\,.
        \end{equation*}
        Thus
        \begin{equation*}
            4\pi \int_{0}^{\infty} r \rho \,dr \leq 4\pi\int_{0}^{\infty} r \tilde{\rho}\,dr + \frac{4\pi}{\tilde{r}} \int_{0}^{\infty} r^{2} \rho \,dr - \frac{4\pi}{\tilde{r}}\int_{0}^{\infty} r^{2} \tilde{\rho}\,dr = 2\pi \sigma_{0}\tilde{r}^{2} = \frac{3}{2} \left( \frac{4\pi \sigma_{0}}{3} \right)^{1/3} M^{2/3}
        \end{equation*}
        and the last inequality follows from \eqref{eqn:sigma0_bound} which gives $4 \pi \sigma_{0}/3 \leq \beta^{3}/M^2$. 
    \end{proof}

    With this, we conclude the proof of Theorem \ref{thm:main_static}.
    Assume the smallness condition \eqref{eqn:beta_redshiftbound} is fulfilled, i.e. 
    \begin{equation*}
        \frac{2\beta}{1-2\beta} < \ln \frac{1}{\varepsilon_{\sigma_{0}}}\,.
    \end{equation*}
    Suppose that $\vartheta(0)\leq\varepsilon_{\sigma_{0}}$ and define $r_{c}$ as in Theorem \ref{thm:static_firstpart} so that $\vartheta(r_{c})=\varepsilon_{\sigma_{0}}$. By Theorem \ref{thm:static_firstpart} b), we then have $\varepsilon_{\sigma_{0}}=e^{\mu_{0}(r_{c})-\mu_{0}(R_{0})}=\vartheta(r_{c})$. Using \eqref{eqn:mu0_lambda0_prime}, \eqref{eqn:explambda_bounds}, $p_0 \leq \rho_0 / 3$ and Lemma \ref{lem:smallness_lemma} we get
    \begin{align*}
    \ln \frac{1}{\varepsilon_{\sigma_{0}}} &= \mu_{0}(R_{0})-\mu_{0}(r_{c})  = \int_{r_{c}}^{R_{0}} \mu_{0}' \,dr  \\
    &= \int_{r_{c}}^{R_{0}}e^{2\lambda_{0}}\left( 4\pi r p_{0} + \frac{m_{0}}{r^{2}} \right) \,dr \\
    &\leq c_{\beta}^2 \int_{0}^{\infty} \left( 4\pi r \frac{\rho_{0}}{3} + \frac{m_{0}}{r^{2}} \right) \,dr  \\
    &= c_{\beta}^2 \frac{1}{3} \int_{0}^{\infty} \left( 4\pi r \rho_{0} \right) \,dr + c_{\beta}^2 \int_{0}^{\infty} \left(  \frac{1}{r^{2}} \int_{0}^{r} 4\pi s^{2}\rho_{0}(s) ds \right) \,dr \\
    &\leq c_{\beta}^2 \frac{\beta}{2} + c_{\beta}^2 \int_{0}^{\infty} 4\pi s^{2}\rho_{0}(s)\left(  \int_{s}^{\infty} \frac{1}{r^{2}}  dr \right) \,ds  \\
    &=c_{\beta}^2 \frac{\beta}{2} + c_{\beta}^2 \int_{0}^{\infty} 4\pi s\rho_{0}(s) \,ds  \\
    &\leq c_{\beta}^2 \frac{\beta}{2} + c_{\beta}^2 \frac{3\beta}{2} \\
    &= \frac{2\beta}{1-2\beta}\,,
    \end{align*} 
    which contradicts \eqref{eqn:beta_redshiftbound}. Hence, we must have that $\vartheta(0)>\varepsilon_{\sigma_{0}}$ and Theorem \ref{thm:static_firstpart} gives the rest. In particular, $\{r: \rho_0(r) = \sigma_0\}= \emptyset$.
\end{proof}

\section{On the smallness condition}
\label{sec:Smallness}

As remarked in the introduction, it is not immediately clear that the smallness condition in \eqref{eqn:beta_redshiftbound} is non-vacuous. We show here that for any $k\in(0, 3/2)$, there are $M>0$ and $\beta \in (0, 1/2)$ small enough to fulfil \eqref{eqn:beta_redshiftbound}.
Since $\varrho$, and thus also $\varrho^{-1}$, is strictly decreasing, we have that $\sigma_0 \mapsto \ln(1/\varepsilon_{\sigma_0})=\ln(1/\varrho^{-1}(\sigma_0))$ is strictly increasing. Hence, condition \eqref{eqn:beta_redshiftbound} is easiest to satisfy for $\sigma_0 = \min \left\{ 1, \frac{3\beta^3}{4\pi M^{2}}\right\}$, cf. \eqref{eqn:sigma0_bound}. We consider first the $\sigma_0 = \frac{3\beta^3}{4\pi M^{2}}$ regime and prove a sufficient condition for \eqref{eqn:beta_redshiftbound} in terms of $M$ and $\beta$. Next, we consider $\sigma_0 = 1$, which is the largest possible $\sigma_0$ and thus allows for the largest possible values of $\beta$ in \eqref{eqn:beta_redshiftbound}. In this regime, it is straightforward to numerically calculate this largest possible $\beta$ which depends only on $k$.

Suppose that $M \geq \left( 3\beta^3 / (4\pi)\right)^{1/2}$. Then $\sigma_0 = 3\beta^3 / (4\pi M^2)$ is admissible and we find a sufficient smallness condition for $\beta$ and $M$ in the following proposition.
\begin{proposition}\label{prop:smallness_M}
    Let $k\in(0, 3/2)$ and define
    \begin{equation*}
        B_{k} := \int_{0}^{1}(1-u)^ku^{1/2}\,du \,, \quad D_{k} := 1-\left( \frac{1}{4\pi \sqrt{ 2 }B_{k}} \right)^{2/(2k+3)}\,.
    \end{equation*}
    Suppose $\beta \in (0, 1/2)$ is small enough to choose $M$ so that
    \begin{equation}\label{eqn:smallness_M}
        \left( \frac{3}{4\pi} \right)^{1/2} \beta^{3/2}\leq M < \left( \frac{3D_{k}^{4}}{64\pi^2 2^k B_{k}} \right)^{1/2} (1-2\beta)^{(3/2+k)/2} \beta^{(3/2-k)/2}\,.
    \end{equation}
    With $M$ like this and $\sigma_{0}= \frac{3\beta^3}{4\pi M^2}$, the smallness condition \eqref{eqn:beta_redshiftbound} holds.
\end{proposition}
\begin{proof}
    First, we find an upper and lower bound on $\varrho(\varepsilon)$ in terms of $\varepsilon \in (0, 1]$. 
    For the lower bound, the main estimate is 
    \begin{equation*}
        \sqrt{ t^{2}-\varepsilon^{2} } = \sqrt{ (t+\varepsilon)(t-\varepsilon) } \geq \sqrt{ 2\varepsilon } \sqrt{t-\varepsilon } \quad \text{ for } \; t \in[\varepsilon, 1]\,,
    \end{equation*}
    which is good when $\varepsilon$ is close to 1. We use the substitutions $t = \varepsilon\sqrt{1+s^2}$ and $u = (t-\varepsilon)/(1-\varepsilon)$ to write
    \begin{align*}
        \varrho(\varepsilon) &= \int_{|v|\leq \sqrt{ \varepsilon^{-2} -1}} \sqrt{ 1+|v|^{2} }\left(1-\varepsilon \sqrt{ 1+|v|^{2} }\right)^k\,dv \\
        &= 4\pi \int_{0}^{\sqrt{ \varepsilon^{-2} -1}}s^2 \sqrt{ 1+s^{2} }\left(1-\varepsilon \sqrt{ 1+s^{2} }\right)^k\,ds  \\
        &= \frac{4\pi}{\varepsilon^4}\int_{\varepsilon}^{1} t^{2}\sqrt{ t^{2}-\varepsilon^{2} } (1-t)^k \,dt \\
        &\geq \frac{4\pi}{\varepsilon^4}\int_{\varepsilon}^{1} \varepsilon^{2} \sqrt{ 2\varepsilon }\sqrt{ t-\varepsilon } (1-t)^k \,dt \\
        &=\frac{4\pi \sqrt{ 2 }}{\varepsilon^{3/2}} \int_{\varepsilon}^{1} \sqrt{ t-\varepsilon }(1-t)^k \,dt \\ 
        &=\frac{4\pi \sqrt{ 2 }}{\varepsilon^{3/2}}  (1-\varepsilon)^{k+3/2} \int_{0}^{1}u^{1/2} (1-u)^k \,du \\
        &=4\pi \sqrt{ 2 }\,B_{k} \varepsilon^{-3/2} (1-\varepsilon)^{k+3/2}  \\
        &\geq4\pi \sqrt{ 2 }\,B_{k} (1-\varepsilon)^{k+3/2} \,,\numberthis\label{eqn:varrho_lower}
    \end{align*}
    where the last inequality follows since $\varepsilon\leq 1$. 
    For the upper estimate, we similarly use
    \begin{equation*}
        \sqrt{ t^{2}-\varepsilon^{2} } = \sqrt{ (t+\varepsilon)(t-\varepsilon) } \leq \sqrt{ 2 } \sqrt{t-\varepsilon } \quad \text{ for } \; t \in[\varepsilon, 1]\,,
    \end{equation*}
    which again is good for $\varepsilon$ close to 1.  Repeating the steps above, we get
    \begin{align*}
        \varrho(\varepsilon) 
        &= \frac{4\pi}{\varepsilon^4}\int_{\varepsilon}^{1} t^{2}\sqrt{ t^{2}-\varepsilon^{2} } (1-t)^k \,dt \\
        &\leq \frac{4\pi}{\varepsilon^4}\int_{\varepsilon}^{1} 1^{2} \sqrt{ 2 }\sqrt{ t-\varepsilon } (1-t)^k \,dt \\
        &=\frac{4\pi \sqrt{ 2 }}{\varepsilon^{4}} \int_{\varepsilon}^{1} \sqrt{ t-\varepsilon }(1-t)^k \,dt \\
        &=4\pi \sqrt{ 2 }\,B_{k} \, \varepsilon^{-4} (1-\varepsilon)^{k+3/2} \,. \numberthis\label{eqn:varrho_upper}
    \end{align*}

    Now, the strategy is as follows. Using that $1\geq \sigma_{0} = \varrho(\varepsilon_{\sigma_{0}})$, \eqref{eqn:varrho_lower} gives a lower bound for $\varepsilon_{\sigma_{0}}$, which can be used to bound $\varepsilon_{\sigma_{0}}^{-4}$ from above. With this in \eqref{eqn:varrho_upper}, we derive an upper bound on $M$ to satisfy the condition \eqref{eqn:beta_redshiftbound}. Specifically, \eqref{eqn:sigma0_bound} and \eqref{eqn:varrho_lower} imply
    \begin{equation*}
        1 \geq \sigma_{0} =  \varrho(\varepsilon_{\sigma_{0}}) \geq 4\pi \sqrt{ 2 }\,B_{k} (1-\varepsilon_{\sigma_{0}})^{k+3/2}\,,
    \end{equation*}
    so
    \begin{equation*}
        \varepsilon_{\sigma_{0}} \geq 1-\left( \frac{1}{4\pi \sqrt{ 2 }B_{k}} \right)^{2/(2k+3)} = D_{k} \in (0, 1)\,.
    \end{equation*}
    Hence, $\varepsilon_{\sigma_{0}}^{-4} \leq D_{k}^{-4}$, and \eqref{eqn:varrho_upper} gives
    \begin{equation*}
        \frac{3\beta^3}{4\pi M^{2}} = \sigma_{0}  = \varrho(\varepsilon_{\sigma_{0}}) \leq 4\pi \sqrt{ 2 }\,B_{k} \, D_{k}^{-4} (1-\varepsilon_{\sigma_{0}})^{k+3/2}\,.
    \end{equation*}
    Rearranging gives
    \begin{equation*}
        (1-\varepsilon_{\sigma_{0}}) \geq \left( \frac{3D_{k}^4 \beta^3}{16\pi^{2}\sqrt{ 2 }\,B_{k} M^2} \right)^{2/(2k+3)} \,.   
    \end{equation*}
    By the bound on $M$ in \eqref{eqn:smallness_M} we then conclude that
    \begin{align}
        \ln\left( \frac{1}{\varepsilon_{\sigma_{0}}} \right)
        \geq (1-\varepsilon_{\sigma_{0}}) 
        \geq \left( \frac{3D_{k}^4 \beta^3}{16\pi^{2}\sqrt{ 2 }\,B_{k} M^2} \right)^{2/(2k+3)}
        > \frac{2\beta}{1-2\beta}\,, \label{eqn:smallness_prop_last}
    \end{align}
    which is exactly the sought \eqref{eqn:beta_redshiftbound}.
\end{proof}
\begin{remark} A few comments on \eqref{eqn:smallness_M} are in order.
    \begin{enumerate}[i)]
        \item For all $k\in (0, 3 /2)$, there is a $\beta\in(0, 1/2)$ so that \eqref{eqn:smallness_M} is possible. The constant in the upper bound of \eqref{eqn:smallness_M} decreases as $k$ increases, since $D_{k}\leq 1$ decreases and $D_k^4$ dominates $2^kB_{k}$, but the power of $\beta$ makes the range of $M$ larger as $k \to 3 /2$.
        \item The upper bound in \eqref{eqn:smallness_M} can be calculated numerically. For all $k$, \eqref{eqn:smallness_M} gives lower values of $M$ and $\beta$ than in the $\sigma_0=1$ regime presented in Table \ref{tab:app_betakl}. However, \eqref{eqn:smallness_M} is a sufficient condition, not a necessary one. For small $\beta$, the upper bound in \eqref{eqn:smallness_M} is far from optimal, mainly due to the estimate $\varepsilon_{\sigma_0}\geq D_k$, which stemmed from $\sigma_0 \leq 1$. 
        Note that here $\sigma_0 = 3\beta^3/(4\pi M^2)$ is small and $\varepsilon_{\sigma_0}$ is close to 1. The bound becomes especially bad as $k$ increases, since $D_k$ decreases with $k$. For large $k$, the $\sigma_0 < 1$ regime can thus allow for larger $M$ with smaller $\beta$ than those given for $\sigma_0=1$ in Table \ref{tab:app_betakl}.
        \item \eqref{eqn:smallness_M} is a sufficient condition for \eqref{eqn:beta_redshiftbound}, but we can deduce a necessary condition of the same form. Specifically, a necessary condition for \eqref{eqn:beta_redshiftbound} in the $\sigma_0 < 1$ regime is given by
        \begin{equation}\label{eqn:smallness_M_necessary}
          \left( \frac{3}{4\pi} \right)^{1/2} \beta^{3/2} \leq M < \left(\frac{3}{64\pi^2 2^k B_{k} D_k^{3/2+k}}\right)^{1/2} (1-2\beta)^{(3/2+k)/2}\beta^{(3/2-k)/2}\,.
        \end{equation}
        Suppose the opposite of the upper bound, then by $\varepsilon_{\sigma_0}\geq D_k$ and \eqref{eqn:varrho_lower} with $\varrho(\varepsilon_{\sigma_0})=\sigma_0 = 3\beta^3/(4\pi M^2)$ we get
        \begin{equation*}
            \ln\frac{1}{\varepsilon_{\sigma_0}} \leq \frac{1-\varepsilon_{\sigma_0}}{\varepsilon_{\sigma_0}} \leq \frac{1-\varepsilon_{\sigma_0}}{D_k} \leq \frac{1}{D_k}\left[\frac{3\beta^3}{16\pi^2\sqrt{2}\,B_{k} M^2} \right]^{\frac{2}{2k+3}} \leq \frac{2\beta}{1-2\beta}\,,
        \end{equation*}
        which contradicts \eqref{eqn:beta_redshiftbound}.
    \end{enumerate}
\end{remark}

Now, suppose instead that $M \leq M_\beta := \left( 3\beta^3 / (4\pi)\right)^{1/2}$ so that $\sigma_0 = 1$ is valid. Since this is the largest admissible $\sigma_0$, this regime gives the largest possible range for $\beta$. Specifically, $\varepsilon_{\sigma_0} = \varepsilon_1 :=\varrho^{-1}(1)$ depends only on $k$ and \eqref{eqn:beta_redshiftbound} gives an upper limit on $\beta$ by $\beta_k := \frac{\ln(1/\varepsilon_{1})}{2(1 + \ln(1/\varepsilon_{1}))} \in (0, 1/2)$. A sufficient condition for \eqref{eqn:beta_redshiftbound} is then that $\beta \in (0, \beta_k)$ and $M \leq M_\beta$. It is straightforward to numerically calculate $\varepsilon_1$, $\beta_{k}$ and $M_{\beta_{k}}$ and we present some reference values in Table \ref{tab:app_betakl}. Recall that $2m/r \leq 2\beta$. 
Without going into details, the general trend is that $\beta_{k}$ and $M_{\beta_{k}}$ increase with $k$.
\begin{table}[htbp]
  \centering
  \caption{Numerically calculated values of $\varepsilon_1$, $\beta_{k}$ and $M_{\beta_{k}}$ for different $k$.}
  \label{tab:app_betakl}
    \begin{tabular}{c|cccccc}
        $k$ & $0.25$ & $0.5$ & $0.75$ & $1$ & $1.25$&$1.49$ \\\hline
        $\varepsilon_{1}$ & $0.800$ & $0.746$ & $0.698$ & $0.655$ & $0.617$ & $0.584$ \\
        $\beta_k$ & $0.091$ & $0.113$ & $0.132$ & $0.148$ & $0.163$ & $0.175$ \\
        $M_{\beta_k}$ & $0.013$ & $0.019$ & $0.023$ & $0.028$ & $0.032$ & $0.036$ \\
    \end{tabular}
\end{table}

In both regimes, \eqref{eqn:beta_redshiftbound} gives a smallness condition on $M$ depending on $\beta$, which is itself bounded by some $\beta_{k}\in (0, 1/2)$. For large $M$, there is no $\beta$ that fulfils \eqref{eqn:beta_redshiftbound}. Indeed, for $\sigma_0 = 1$ we require $M \lesssim \beta^{3/2}\leq \beta_k^{3/2}$, and for $\sigma_0 = 3\beta^3/(4\pi M^2)$, \eqref{eqn:smallness_M_necessary} shows that $M$ is bounded by some constant depending only on $k$. However, as we shall see next, it is possible to rescale the system to attain any $M>0$ if we generalise the functional in \eqref{eqn:intro_Dfunc}.

\subsection{Scaling of the system} \label{sec:systemscaling}
To conclude this discussion, we must remark on the scaling properties of the system given in \cite[Lemma 5.1]{AndreassonKunze2025_ExistanceOfMinimizer}. Specifically, if $f(x, v)$ is a static solution with total mass $M$, then $f_\gamma(x, v) = \gamma^2 f(\gamma x, v)$ is a static solution with
\begin{equation*}
    M_\gamma = \gamma^{-1}M , \quad \rho_\gamma(r)=\gamma^2\rho(\gamma r), \quad m_\gamma(r) = \gamma^{-1}m(\gamma r), \quad \lambda_{\gamma}(r)= \lambda(\gamma r)\,.
\end{equation*}
In particular, $m_\gamma(r)/r = m(\gamma r)/(\gamma r) = m(\tilde{r})/\tilde{r}$, so the compactness, and thus also $\beta$, is invariant under the scaling. 

The original functional considered in \cite{Wolansky2001} is
\begin{equation}\label{eqn:Dfunc_alpha}
    \mathcal D_\alpha(f)=\int_{\R^3}\int_{\R^3} e^{\lambda}(\chi(f)-\alpha f)\,dxdv\,,
\end{equation}
for $\alpha > 0$.
In \cite{AndreassonKunze2025_ExistanceOfMinimizer} and the present paper, the normalisation $\alpha=1$ is used and $\mathcal D=\mathcal D_1$, cf. \eqref{eqn:intro_Dfunc}. Since $\lambda_{\gamma}(r)= \lambda(\gamma r)$, we get
\begin{align*}
    \mathcal D_\alpha(f_\gamma) &= \int_{\R^3}\int_{\R^3} e^{\lambda_\gamma(r)}(\chi(f_\gamma(x, v))-\alpha f_\gamma(x, v))\,dxdv\\
    &= \gamma^{-3} \int_{\R^3}\int_{\R^3} e^{\lambda(\gamma r)}(\gamma^{2+2/k}\chi(f(\gamma x, v))-\alpha \gamma^2 f(\gamma x, v))\,d(\gamma x)dv\\
    &= \gamma^{2/k-1} \int_{\R^3}\int_{\R^3} e^{\lambda(\tilde{r})}(\chi(f(\tilde{x}, v))-\alpha \gamma^{-2/k} f(\tilde{x}, v))\,d\tilde{x}dv\\
    &=\gamma^{2/k-1}\,\mathcal D_{\alpha\gamma^{-2/k}}(f)\,.
\end{align*}
In total, $f\mapsto f_\gamma$ maps $\mathcal A_{M,\sigma_0}$ bijectively onto $\mathcal A_{M/\gamma,\gamma^2\sigma_0}$ and $f_0$ minimises $\mathcal D_1$ over $\mathcal A_{M,\sigma_0}$
if and only if $f_{0 \, \gamma}$ minimises $\mathcal D_{\gamma^{2/k}}$ over $\mathcal A_{M/\gamma,\gamma^2\sigma_0}$. 

Now, let $\sigma_{0\,\gamma}=\gamma^2\sigma_0$ be the obstacle of the rescaled problem. Then the condition on $\beta$ in \eqref{eqn:beta_redshiftbound} can be rewritten in a scale invariant way as
\begin{equation}\label{eqn:beta_redshift_invariant}
    \frac{2\beta}{1-2\beta} < \ln\left( \frac{1}{\varrho^{-1}(\sigma_{0\,\gamma} / \gamma^2)}\right)\,,
\end{equation}
and gives an upper limit $\beta_k\in(0, 1/2)$ depending only on $k$ as in Table \ref{tab:app_betakl}. By the scaling, we can thus attain static solutions as minimisers for any $M>0$ and $\beta \in (0, \beta_k)$ at the price of changing $\alpha$ in \eqref{eqn:Dfunc_alpha}. From $f_0 \leq 1$, we get $f_{0\,\gamma} \leq \gamma^2$, so large masses, $\gamma \ll 1$, correspond to small amplitudes.

To make things more explicit, as in Proposition \ref{prop:smallness_M}, a sufficient condition for \eqref{eqn:beta_redshift_invariant} is
\begin{equation}\label{eqn:smallness_M_scaled}
    \left( \frac{3}{4\pi} \right)^{1/2} \beta^{3/2}\leq \gamma M_\gamma < \left( \frac{3D_{k}^{4}}{64\pi^2 2^k B_{k}} \right)^{1/2} (1-2\beta)^{(3/2+k)/2} \beta^{(3/2-k)/2}\,.
\end{equation}
Now this is a condition only on $\beta$ since we can obtain any $M_\gamma>0$ by choosing $\gamma$ accordingly and letting $\alpha =\gamma^{2/k}$ in \eqref{eqn:Dfunc_alpha}. Note that the sufficiency of \eqref{eqn:smallness_M_scaled} follows immediately from Proposition \ref{prop:smallness_M}, since both \eqref{eqn:beta_redshift_invariant} and \eqref{eqn:smallness_M_scaled} reduce to the condition on the unscaled data in \eqref{eqn:beta_redshiftbound} and \eqref{eqn:smallness_M}.

\vspace{0.5cm}
\section*{Acknowledgements}
The first author gratefully acknowledges support from the Swedish Research Council (grant no. 2025-05295), and warmly thanks Markus Kunze for many enlightening discussions on this project over the past decade.

\vspace{0.5cm}
\bibliography{references.bib}
\bibliographystyle{abbrv}

\end{document}